\documentclass[12pt,epsfig]{article}  
\usepackage{amsmath}
\usepackage{amssymb}
\usepackage{graphicx}
\usepackage{subfig}
\usepackage{float}
\usepackage{commath}
\usepackage[left=2.0cm,right=2.0cm, top=2.5cm,bottom=2.5cm]{geometry}
\usepackage{cite}
\usepackage{geometry}
\usepackage{graphicx}
\usepackage{amsmath, amssymb, amsfonts}
\usepackage{hyperref}
\usepackage{cite}
\usepackage{subcaption} 
\usepackage{placeins}
\usepackage{booktabs}
\usepackage{titlesec}
\usepackage{fancyhdr}
\usepackage{caption}
\usepackage[]{geometry}
\usepackage[latin1]{inputenc}
\usepackage{commath}
\usepackage{amsmath}
\usepackage{graphicx}
\usepackage{subfig}
\usepackage{xcolor}
\usepackage{colortbl}
\usepackage{upgreek}
\usepackage{textgreek}
\usepackage{bm}
\usepackage{tabularx}
\usepackage{array}
\usepackage{xcolor} 
\usepackage{tikz-cd} 
\usepackage{multirow}
\usepackage{caption}
\usepackage{tikz}
\usetikzlibrary{decorations.markings,decorations.pathmorphing}

\tikzset{
fermion/.style={
thick,
postaction={
decorate
},
decoration={
markings,
mark=at position 0.5 with {\arrow{>}}
}
},
scalar/.style={
thick,
dashed
},
photon/.style={
decorate,
decoration={snake,amplitude=2pt,segment length=7pt},
thick
}
}
\begin{document}

\newcommand{\sheptitle}
{Leptogenesis in an \(A_4\) model consistent with maximal \(\theta_{23}\) and maximal \(\delta\)}
\newcommand{\shepauthor}{
Rupak Chakrabarty\footnote{E-mail: rs\_rupakchakrabarty@dibru.ac.in},
Chandan Duarah\footnote{E-mail: chandanduarah@dibru.ac.in}
}
\newcommand{\shepaddress}
   {Department of Physics, Dibrugarh University,
               Dibrugarh - 786004, India}
\newcommand{\shepabstract}
{
In this work, we investigate the generation of the baryon asymmetry of the Universe through leptogenesis in an \(A_4\times Z_2\times Z_4\) flavour framework based on the Type-I seesaw mechanism. The model accommodates \(\mu\)-\(\tau\) reflection symmetry in an appropriate generalized CP-symmetric limit, leading to maximal atmospheric mixing, \(\theta_{23}=\pi/4\), and maximal Dirac CP violation, with \(\delta=\pi/2\) or \(3\pi/2\). We show that the dimension-four neutrino Yukawa interactions alone yield vanishing CP asymmetries in the individual scalar channels. We therefore introduce two symmetry-allowed dimension-five operators involving the existing flavon field. These operators modify the neutrino Yukawa structure and generate non-zero CP asymmetries in the decays of the first and third heavy Majorana neutrinos. Our numerical analysis further shows that the observed baryon asymmetry can be successfully reproduced.\\
\textbf{Keywords:} Discrete $A_4$ symmetry, $\mu$--$\tau$ reflection symmetry,  type-I seesaw, leptogenesis.
}
\begin{titlepage}
\begin{flushright}
\end{flushright}
\begin{center}
{\large{\bf\sheptitle}}\\[10pt]
\shepauthor\\[5pt]
{\it\shepaddress}\\[20pt]
{\bf Abstract}
\end{center}
\setcounter{page}{0}
\shepabstract
\end{titlepage}

\section{Introduction}
\label{sec:introduction}

Neutrino oscillation studies have provided compelling evidence for the three-flavour description of neutrino mixing, demonstrating that neutrinos possess non-zero masses and can transform from one flavour state into another during propagation. This phenomenon is mathematically characterised by the Pontecorvo-Maki-Nakagawa-Sakata (PMNS) matrix, a unitary \(3\times 3\) matrix that establishes the relationship between the neutrino flavour eigenstates and their corresponding mass eigenstates. In the
standard parametrisation\cite{SN}, the lepton mixing matrix is written as
\begin{equation}
U_{\rm PMNS} =
\begin{pmatrix}
c_{12}c_{13} & s_{12}c_{13} & s_{13}e^{-i\delta}\\
-s_{12}c_{23}-c_{12}s_{23}s_{13}e^{i\delta}
& c_{12}c_{23}-s_{12}s_{23}s_{13}e^{i\delta}
& s_{23}c_{13}\\
s_{12}s_{23}-c_{12}c_{23}s_{13}e^{i\delta}
& -c_{12}s_{23}-s_{12}c_{23}s_{13}e^{i\delta}
& c_{23}c_{13}
\end{pmatrix}P_\nu ,
\label{eq:PMNS}
\end{equation}
where $c_{ij}=\cos\theta_{ij}$ and $s_{ij}=\sin\theta_{ij}$,
with $ij=12,13,23$. The three mixing angles correspond to the
solar ($\theta_{12}$), reactor ($\theta_{13}$), and atmospheric
($\theta_{23}$) mixing angles, respectively, while $\delta$
represents the Dirac CP-violating phase. The diagonal matrix
$P_\nu=\operatorname{Diag}(e^{i\rho},e^{i\sigma},1)$ contains
the two Majorana CP phases. Since there is no direct experimental
information on these phases, which may be probed through
neutrinoless double-beta decay ($0\nu\beta\beta$) experiments\cite{GomezCadenas2023} ,
they are not considered in the subsequent discussion.

Global analyses of neutrino oscillation data have constrained the
mixing angles $\theta_{12}$ and $\theta_{13}$ with high precision,
while the atmospheric mixing angle $\theta_{23}$ is found to be
close to its maximal value. However, its precise position, whether
in the lower or higher octant, remains an open question.
Measurements from solar, atmospheric, reactor, and long-baseline
neutrino oscillation experiments have played a crucial role in
determining the neutrino mixing parameters and the corresponding
mass-squared differences\cite{Abe2025SKT2K,Abe2024SK,Allega2025SNO,Adamson2020MINOS,An2025DayaBay,Bak2018RENO,deKerret2020DoubleChooz,Abe2023T2K1,Abe2023T2K2,Himmel2020NOvA,Wolcott2024NOvA,Abbasi2025IceCube,Eguchi2003KamLAND}. Recent T2K and NO$\nu$A\cite{Abe2023T2K1,Abe2023T2K2,Himmel2020NOvA,Wolcott2024NOvA} results also indicate a preference for Dirac CP phases near $3\pi/2$ in certain mass-ordering scenarios. Although oscillation experiments cannot determine the absolute neutrino mass scale, they measure $\Delta m_{21}^{2}$ and $|\Delta m_{31}^{2}|$, allowing two possible mass orderings: normal ordering (NO), $m_1<m_2<m_3$, and inverted ordering (IO), $m_3<m_1<m_2$. Cosmological observations additionally impose the constraint $\sum_i m_i<0.12~\mathrm{eV}$\cite{RoyChoudhury2020}. The neutrino oscillation parameters obtained from recent global-fit analyses are presented in Table~1, with details available in Ref.~\cite{Esteban2024}.

The observed structure of the lepton mixing matrix, particularly the approximate equality $|U_{\mu i}|\simeq |U_{\tau i}|$ $(i=1,2,3)$, suggests the possibility of an underlying symmetry in the neutrino sector. Among the various symmetry-based approaches, $\mu$--$\tau$ reflection symmetry\cite{Harrison2002,Xing2023} provides a well-motivated and phenomenologically viable framework. It corresponds to a combined transformation involving the exchange of the muon and tau flavours and charge conjugation. In terms of the lepton mixing matrix, this symmetry is expressed as
\begin{equation}
U_{\rm PMNS}=A_{\mu\tau}U_{\rm PMNS}^{*}\zeta,
\label{eq:mutau_U}
\end{equation}
where $A_{\mu\tau}$ denotes the $\mu$--$\tau$ exchange operator,
\begin{equation}
A_{\mu\tau}=
\begin{pmatrix}
1&0&0\\
0&0&1\\
0&1&0
\end{pmatrix},
\label{eq:mutau_exchange}
\end{equation}
and $\zeta=\operatorname{Diag}(\eta_1,\eta_2,\eta_3)$, with $\eta_i=\pm1$. This symmetry leads to the characteristic predictions
\begin{equation}
\theta_{23}=\frac{\pi}{4},
\qquad
\delta=\frac{\pi}{2} \text{or}\ \frac{3\pi}{2},
\label{eq:mutau_predictions}
\end{equation}
corresponding to maximal atmospheric mixing and maximal Dirac CP violation, respectively, while allowing a non-zero reactor mixing angle $\theta_{13}$. These predictions make $\mu$--$\tau$ reflection symmetry particularly interesting in light of the present experimental indications concerning neutrino mixing.

The symmetry condition in Eq.~(\ref{eq:mutau_U}) can also be translated into a corresponding constraint on the Majorana neutrino mass matrix. In the basis where the charged-lepton mass matrix is diagonal, the neutrino mass matrix is diagonalized through
\begin{equation}
M_\nu=U_{\rm PMNS}M_\nu^{D}U_{\rm PMNS}^{T},
\label{eq:diagonalization_Mnu}
\end{equation}
where $M_\nu^{D}=\operatorname{Diag}(m_1,m_2,m_3)$. Consequently, the $\mu$--$\tau$ reflection symmetry imposes the following condition on the Majorana neutrino mass matrix:
\begin{equation}
M_\nu=A_{\mu\tau}M_\nu^{*}A_{\mu\tau}.
\label{eq:mutau_Mnu}
\end{equation}
The most general mass-matrix structure satisfying this condition can be parametrized as
\begin{equation}
M_\nu=
\begin{pmatrix}
m_{ee} & m_{e\mu} & m_{e\mu}^{*}\\
m_{e\mu} & m_{\mu\mu} & m_{\mu\tau}\\
m_{e\mu}^{*} & m_{\mu\tau} & m_{\mu\mu}^{*}
\end{pmatrix},
\label{eq:mutau_texture}
\end{equation}
where $m_{ee}$ and $m_{\mu\tau}$ are real parameters. This characteristic texture provides a direct realization of $\mu$--$\tau$ reflection symmetry at the level of the neutrino mass matrix. Owing to its predictive nature and its implications for lepton mixing and CP violation, this symmetry has received considerable attention in the literature \cite{Liu2017,Nath2018,King2019,Zhao2022,Nishi2017,Goswami2019,Zhao2017,Xing2021,Liao2020,Zhao2018,Xing2017,Duarah2021}. In this context, realizing the corresponding mass-matrix structure within discrete flavour symmetry frameworks remains an interesting direction of investigation.

Motivated by the characteristic predictions of $\mu$--$\tau$ reflection symmetry, in our previous work\cite{Chakrabarty2026} we developed an $A_4$ flavour model by extending the Standard Model (SM) gauge symmetry $SU(2)_L\times U(1)_Y$, with the specific aim of realizing the $\mu$--$\tau$ reflection symmetric neutrino mass-matrix texture given in Eq.~(\ref{eq:mutau_texture}). The framework is further supplemented by a $Z_2\times Z_4$ symmetry to forbid unwanted terms in the Lagrangian. The model incorporates an extended scalar sector and three right-handed neutrinos, facilitating the realization of the Type-I seesaw mechanism. The interplay of the imposed flavour symmetries and the extended scalar sector leads to constrained structures of the Dirac and Majorana neutrino mass matrices, thereby realizing the desired $\mu$--$\tau$ reflection symmetric neutrino mass texture. It is also worth mentioning that $A_4$ flavour symmetry has been
widely explored in the literature in the context of neutrino mass
models, employing the Type-I seesaw mechanism as well as other
seesaw realizations to explain the observed pattern of neutrino
masses and lepton mixing
\cite{Babu2003,Grimus2003,CCN2012,He2015,Ma2001,He2006,Brahmachari2008,King2012,Altarelli2005,Altarelli2006,Altarelli2010,Ma2004,Ahn2012,Karmakar2015}.

In general, the effective light-neutrino mass matrix obtained through the seesaw mechanism contains complex elements. Within the present framework, the $\mu$--$\tau$ reflection-symmetric structure emerges in the generalized CP-symmetric limit, where the relevant Yukawa couplings and vacuum expectation values are real. In this limit, the neutrino mass matrix predicts maximal atmospheric mixing and maximal Dirac CP violation, as given in Eq.~(\ref{eq:mutau_predictions}). Beyond this limit, the framework allows deviations from these predictions and can accommodate the observed neutrino oscillation data. Thus, the model provides a viable description of low-energy neutrino phenomenology. Nevertheless, whether the same framework can also explain the observed matter-antimatter asymmetry of the Universe remains an important question to be addressed.

The observed Universe exhibits a pronounced asymmetry between
matter and antimatter, and explaining its origin remains one of
the fundamental open problems in particle physics and cosmology.
Among the various mechanisms proposed to explain this asymmetry,
leptogenesis provides an attractive possibility by establishing
a connection between the neutrino sector and the baryon
asymmetry of the Universe \cite{Fukugita1986,Davidson2008}.
In this scenario, a lepton asymmetry
is generated in the early Universe and subsequently converted
into a baryon asymmetry through electroweak sphaleron processes.
In particular, the Type-I seesaw framework provides a natural
setting for realizing leptogenesis through the decays of heavy
right-handed Majorana neutrinos. The interference between
different decay amplitudes can generate a CP asymmetry, which,
together with the departure from thermal equilibrium, can lead
to the generation of a net lepton asymmetry. This makes
leptogenesis an interesting possibility for exploring the
high-energy CP-violating structure of neutrino mass models
\cite{Davidson2008}.

Although our previous $A_4$ flavour model successfully
accommodates the observed pattern of lepton mixing and the
characteristic predictions of $\mu$--$\tau$ reflection symmetry,
its minimal realization does not provide a sufficient source
of CP violation for generating the observed baryon asymmetry
through leptogenesis. This motivates us to investigate whether
the original framework can be extended to incorporate the
required high-energy CP violation without disturbing its
successful flavour structure or introducing additional flavon
fields. In this context, higher-dimensional neutrino
interactions offer an interesting possibility, as they can
generate additional contributions to the neutrino Yukawa
sector and introduce new sources of CP violation.

In the present work, we extend our previous $A_4$ flavour
model by introducing two symmetry-allowed dimension-five
operators involving the right-handed neutrinos, the $A_4$
triplet flavon $\chi$, and the scalar doublet $\eta_1$.
These operators arise from the symmetric and antisymmetric
contractions of the $A_4$ triplets and are parametrized by
the couplings $\lambda_s$ and $\lambda_a$, respectively.
After spontaneous symmetry breaking, they generate
additional contributions to the Dirac-neutrino Yukawa
matrix, proportional to the ratio $v_\chi/\Lambda$.
Consequently, the resulting Yukawa structure in the
heavy Majorana neutrino mass basis contains the
off-diagonal terms required for generating a non-zero
CP asymmetry. For the texture considered in this work,
the relevant interference occurs between the first and
third heavy Majorana neutrinos, whereas the contribution
from the second heavy neutrino vanishes at the considered
order. Thus, the higher-dimensional operators provide
an additional source of high-energy CP violation while
preserving the original field content and flavour
structure of the model.

We further investigate the implications of these
higher-dimensional interactions for thermal leptogenesis
and examine whether the resulting baryon asymmetry can
be consistent with the observed value. The CP asymmetries
associated with the heavy Majorana neutrino decays and
the corresponding washout effects are considered in the
analysis. For the numerical investigation, we adopt an
$\eta_1$-channel-dominance approximation, neglecting
the contributions of the other scalar channels to the
decay widths and washout effects. This approximation
allows us to estimate the resulting baryon asymmetry
within a simplified framework. We explore the dependence
of the baryon asymmetry on the relevant model parameters
and identify a representative parameter space that
reproduces the observed baryon asymmetry of the Universe.
Our results demonstrate that higher-dimensional neutrino
interactions can provide a viable source of leptogenesis
within the $A_4$ flavour framework.

The rest of the paper is organized as follows. In Sec.~\ref{sec:model},
we present the flavour structure of the model and introduce the
higher-dimensional interactions relevant to our analysis. Section~3
is devoted to leptogenesis and is divided into two subsections:
Sec.~3.1 discusses leptogenesis within the renormalizable framework,
while Sec.~3.2 examines the effects of the higher-dimensional
operators on the CP asymmetries and the resulting baryon asymmetry.
In Sec.~4, we present the numerical analysis and discuss the
compatibility of our results with the observed baryon asymmetry.
Finally, Sec.~5 presents the summary and discussion.

\begin{table}[t!]
\centering
\renewcommand{\arraystretch}{1.2}
\setlength{\tabcolsep}{8pt}
\begin{tabular}{lcccc}
\toprule
& \multicolumn{2}{c}{Normal Ordering (NO)}
& \multicolumn{2}{c}{Inverted Ordering (IO)} \\
\cmidrule(lr){2-3}\cmidrule(lr){4-5}
Parameter & Best-fit & $3\sigma$ range
& Best-fit & $3\sigma$ range \\
\midrule

\multicolumn{5}{c}{\textbf{Without SK}} \\
\midrule
$\sin^2\theta_{12}$ 
& 0.307 & 0.275--0.345
& 0.308 & 0.275--0.345 \\

$\sin^2\theta_{23}$ 
& 0.561 & 0.430--0.596
& 0.562 & 0.437--0.597 \\

$\sin^2\theta_{13}$ 
& 0.02195 & 0.02023--0.02376
& 0.02224 & 0.02053--0.02397 \\

$\delta$ 
& $177^\circ$ & $96$--$422^\circ$
& $285^\circ$ & $201$--$348^\circ$ \\

$\Delta m^2_{21}$ ($10^{-5}\,\mathrm{eV}^2$)
& 7.49 & 6.92--8.05
& 7.49 & 6.92--8.05 \\

$\Delta m^2_{32(31)}$ ($10^{-3}\,\mathrm{eV}^2$)
& 2.534 & 2.463--2.606
& $-2.510$ & $-2.584$--$-2.438$ \\

\midrule
\multicolumn{5}{c}{\textbf{With SK}} \\
\midrule
$\sin^2\theta_{12}$ 
& 0.308 & 0.275--0.345
& 0.308 & 0.275--0.345 \\

$\sin^2\theta_{23}$ 
& 0.470 & 0.435--0.586
& 0.550 & 0.440--0.584 \\

$\sin^2\theta_{13}$ 
& 0.02215 & 0.02030--0.02388
& 0.02231 & 0.02060--0.02409 \\

$\delta$ 
& $212^\circ$ & $214$--$364^\circ$
& $274^\circ$ & $201$--$335^\circ$ \\

$\Delta m^2_{21}$ ($10^{-5}\,\mathrm{eV}^2$)
& 7.49 & 6.92--8.05
& 7.49 & 6.92--8.05 \\

$\Delta m^2_{32(31)}$ ($10^{-3}\,\mathrm{eV}^2$)
& 2.513 & 2.451--2.578
& $-2.484$ & $-2.547$--$-2.421$ \\

\bottomrule
\end{tabular}
\caption{Best-fit values and $3\sigma$ allowed ranges of neutrino
oscillation parameters for normal ordering (NO) and inverted
ordering (IO), with and without Super-Kamiokande (SK) data,
based on the global analysis of Ref.~\cite{Esteban2024}.}
\label{tab:globalfit}
\end{table}

\section{Basic structure of the model with higher-dimensional operators}
\label{sec:model}
The model is based on the Standard Model gauge symmetry supplemented by the discrete flavor symmetry
$A_4\times Z_2\times Z_4$. The field content and their transformation properties are kept unchanged from our previous work, Ref.~\cite{Chakrabarty2026}. In particular, the three left-handed lepton doublets $l_L$ and the three right-handed neutrinos $N_R$ transform as $A_4$ triplets, while the right-handed charged leptons are assigned to the three inequivalent $A_4$ singlet representations. The scalar sector contains the $A_4$ triplet $\Phi$, three $A_4$-singlet scalar doublets $\eta_{1,2,3}$, and the flavon triplet $\chi$. In the present work, we extend the neutrino sector by incorporating two higher-dimensional operators without introducing any additional fields. The field content and the corresponding transformation properties under the imposed symmetries are summarized in Table~2.

The transformation properties listed in Table~2 allow the following renormalizable lepton Yukawa interactions. These terms correspond to the charged-lepton sector (first row), the Dirac neutrino sector (second row), and the Majorana mass terms for the right-handed neutrinos (third row). The resulting Lagrangian, invariant under the imposed gauge and discrete symmetries, can be written as
\begin{equation}
\begin{aligned}
\mathcal{L}_{Y} ={}&
y_e\left(\overline{l_L}\Phi\right)_{1}l_R^1
+y_\mu\left(\overline{l_L}\Phi\right)_{1'}l_R^2
+y_\tau\left(\overline{l_L}\Phi\right)_{1''}l_R^3
\\
&+\lambda_N^1\left(\overline{l_L}N_R\right)_{1}\eta_1
+\lambda_N^2\left(\overline{l_L}N_R\right)_{1''}\eta_2
+\lambda_N^3\left(\overline{l_L}N_R\right)_{1'}\eta_3
\\
&+m\left(\overline{N_R^c}N_R\right)_{1}
+\lambda_\chi\left(\overline{N_R^c}N_R\right)_{3}\chi
+\text{h.c.}
\end{aligned}
\end{equation}

After spontaneous symmetry breaking, the scalar fields acquire vacuum expectation values with the following alignments:
\begin{equation}
\begin{aligned}
\langle\Phi\rangle &= (v_\Phi,v_\Phi,v_\Phi),\\
\langle\eta_1\rangle &= \langle\eta_2\rangle
= \langle\eta_3\rangle = v_\eta,\\
\langle\chi\rangle &= (0,v_\chi,0).
\end{aligned}
\label{eq:vev}
\end{equation}
The scalar potential and the corresponding minimization conditions leading to these vacuum configurations were discussed in detail in Ref.~\cite{Chakrabarty2026}.

The charged-lepton mass matrix is generated by the first row of the Yukawa Lagrangian after the $A_4$-triplet scalar field $\Phi$ acquires the vacuum expectation value specified in Eq.~(\ref{eq:vev}). Using the $A_4$ multiplication rules, the resulting mass matrix can be written as
\begin{equation}
M_\ell =
\begin{pmatrix}
y_e v_\Phi & y_\mu v_\Phi & y_\tau v_\Phi\\
y_e v_\Phi \omega & y_\mu v_\Phi \omega^2 & y_\tau v_\Phi \omega\\
y_e v_\Phi \omega^2 & y_\mu v_\Phi \omega & y_\tau v_\Phi \omega^2
\end{pmatrix},
\qquad
\omega=e^{2\pi i/3}.
\label{eq:Mell}
\end{equation}

The charged-lepton mass matrix can be brought to the diagonal basis by means of
a bi-unitary transformation,
\begin{equation}
U_{\ell}^{\dagger}\,M_{\ell}\,U_R=M_{\ell}^{\rm diag}.
\end{equation}
For the mass matrix obtained above, the required transformation of the
left-handed charged leptons is
\begin{equation}
U_{\ell}=\frac{1}{\sqrt{3}}
\begin{pmatrix}
1 & 1 & 1 \\[1mm]
1 & \omega & \omega^2 \\[1mm]
1 & \omega^2 & \omega
\end{pmatrix},
\end{equation}
while the right-handed fields do not require any additional rotation, i.e.,
$U_R=\mathbb{I}$. Consequently, the charged-lepton mass matrix in the
diagonal basis takes the form
\begin{equation}
M_{\ell}^{\rm diag}=
\begin{pmatrix}
\sqrt{3}\,y_e v_{\Phi} & 0 & 0 \\[1mm]
0 & \sqrt{3}\,y_\mu v_{\Phi} & 0 \\[1mm]
0 & 0 & \sqrt{3}\,y_\tau v_{\Phi}
\end{pmatrix}.
\end{equation}
The corresponding charged-lepton masses are therefore identified as
\begin{equation}
m_e=\sqrt{3}\,y_e v_{\Phi},\qquad
m_\mu=\sqrt{3}\,y_\mu v_{\Phi},\qquad
m_\tau=\sqrt{3}\,y_\tau v_{\Phi}.
\end{equation}

\begin{table}[t]
\centering
\renewcommand{\arraystretch}{1.25}
\setlength{\tabcolsep}{9pt}
\begin{tabular}{c|cccccccccc}
\hline
 & $l_L$ & $l_R^1$ & $l_R^2$ & $l_R^3$ & $N_R^i$
 & $\Phi$ & $\chi$ & $\eta_1$ & $\eta_2$ & $\eta_3$ \\
\hline
$SU(2)_L$ & 2 & 1 & 1 & 1 & 1 & 2 & 1 & 2 & 2 & 2 \\
$A_4$ & 3 & 1 & $1''$ & $1'$ & 3 & 3 & 3 & 1 & $1'$ & $1''$ \\
$Z_2$ & $+$ & $+$ & $+$ & $+$ & $-$ & $+$ & $+$ & $-$ & $-$ & $-$ \\
$Z_4$ & $\omega$ & $\omega^3$ & $\omega^3$ & $\omega^3$ & $\omega^3$
& $\omega^2$ & 1 & $\omega^2$ & $\omega^2$ & $\omega^2$ \\
\hline
\end{tabular}
\caption{Field content and transformation properties under
$SU(2)_L\times A_4\times Z_2\times Z_4$.}
\label{tab:field_content}
\end{table}

The neutrino Dirac mass matrix originates from the renormalizable interactions involving $l_L$, $N_R$, and the scalar doublets $\eta_{1,2,3}$. Upon inserting the corresponding vacuum expectation values, the renormalizable contribution to the Dirac mass matrix is obtained as
\begin{equation}
M_D =
v_\eta
\begin{pmatrix}
\lambda_N^1+\lambda_N^2+\lambda_N^3 & 0 & 0\\
0 & \lambda_N^1+\omega^2\lambda_N^2+\omega\lambda_N^3 & 0\\
0 & 0 & \lambda_N^1+\omega\lambda_N^2+\omega^2\lambda_N^3
\end{pmatrix},
\label{eq:MD}
\end{equation}
It is worth emphasizing that the renormalizable operator
$(\bar{l}_L N_R)\Phi$, despite being compatible with the $A_4$ symmetry,
is not allowed by the full discrete symmetry of the model. In particular,
the imposed $Z_2$ and $Z_4$ charge assignments forbid this interaction.
Consequently, no additional contribution to the Dirac neutrino mass matrix
arises from $\Phi$, and the structure of $M_D$ is determined solely by the
interactions involving $\eta_{1,2,3}$.

The Majorana mass matrix of the right-handed neutrinos arises from the
third row of the Yukawa Lagrangian. Using the vacuum alignment of the
flavon field $\chi$ given in Eq.~(\ref{eq:vev}), the resulting mass matrix
takes the form
\begin{equation}
M_R =
\begin{pmatrix}
m & 0 & \lambda_\chi v_\chi\\
0 & m & 0\\
\lambda_\chi v_\chi & 0 & m
\end{pmatrix}.
\label{eq:MR}
\end{equation}

With the Dirac and Majorana mass matrices given in Eqs.~(\ref{eq:MD})
and~(\ref{eq:MR}), the light-neutrino mass matrix is generated through
the Type-I seesaw mechanism. It is given by
\begin{equation}
M_\nu=-M_D M_R^{-1}M_D^T.
\label{eq:Mnu_seesaw}
\end{equation}
Using the expressions for $M_D$ and $M_R$, the resulting light-neutrino
mass matrix takes the form
\begin{equation}
M_\nu=
\begin{pmatrix}
M_{\nu}^{11} & 0 & M_{\nu}^{13}\\
0 & M_{\nu}^{22} & 0\\
M_{\nu}^{13} & 0 & M_{\nu}^{33}
\end{pmatrix},
\label{eq:Mnu}
\end{equation}

with
\begin{equation}
\begin{aligned}
M_{\nu}^{11} &=
-\frac{m v_\eta^2}
{m^2-(\lambda_\chi v_\chi)^2}
\left(\lambda_N^1+\lambda_N^2+\lambda_N^3\right)^2,\\[2mm]
M_{\nu}^{13} &=
\frac{\lambda_\chi v_\chi\,v_\eta^2}
{m^2-(\lambda_\chi v_\chi)^2}
\left(\lambda_N^1+\lambda_N^2+\lambda_N^3\right)
\left(\lambda_N^1+\omega\lambda_N^2+\omega^2\lambda_N^3\right),\\[2mm]
M_{\nu}^{22} &=
-\frac{v_\eta^2}{m}
\left(\lambda_N^1+\omega^2\lambda_N^2+\omega\lambda_N^3\right)^2,\\[2mm]
M_{\nu}^{33} &=
-\frac{m v_\eta^2}
{m^2-(\lambda_\chi v_\chi)^2}
\left(\lambda_N^1+\omega\lambda_N^2+\omega^2\lambda_N^3\right)^2.
\end{aligned}
\label{eq:Mnu_elements}
\end{equation}

To examine the neutrino mixing properties, we first express the light-neutrino mass matrix in the basis where the charged-lepton mass matrix is diagonal. This is achieved through the transformation
\begin{equation}
\widehat M_\nu
=U_\ell^\dagger M_\nu U_\ell^*,
\end{equation}
where \(U_\ell\) is the unitary matrix that diagonalizes the left-handed charged-lepton sector. Substituting the mass matrix obtained in the renormalizable framework, we find
\begin{equation}
\begin{aligned}
\widehat M_\nu
&=U_\ell^\dagger M_\nu U_\ell^*\\
&=\frac{1}{3}
\resizebox{0.98\textwidth}{!}{$
\begin{pmatrix}
M_\nu^{11}+2M_\nu^{13}+M_\nu^{22}+M_\nu^{33}
&
M_\nu^{11}-\omega^2M_\nu^{13}+\omega^2M_\nu^{22}+\omega M_\nu^{33}
&
M_\nu^{11}-\omega M_\nu^{13}+\omega M_\nu^{22}+\omega^2M_\nu^{33}
\\[1mm]
M_\nu^{11}-\omega^2M_\nu^{13}+\omega^2M_\nu^{22}+\omega M_\nu^{33}
&
M_\nu^{11}+2\omega M_\nu^{13}+\omega M_\nu^{22}+\omega^2M_\nu^{33}
&
M_\nu^{11}-M_\nu^{13}+M_\nu^{22}+M_\nu^{33}
\\[1mm]
M_\nu^{11}-\omega M_\nu^{13}+\omega M_\nu^{22}+\omega^2M_\nu^{33}
&
M_\nu^{11}-M_\nu^{13}+M_\nu^{22}+M_\nu^{33}
&
M_\nu^{11}+2\omega^2M_\nu^{13}+\omega^2M_\nu^{22}+\omega M_\nu^{33}
\end{pmatrix}
$}.
\end{aligned}
\label{eq:Mnu_charged_basis}
\end{equation}

The structure of $\widehat M_\nu$ provides the basis for studying $\mu$--$\tau$ reflection symmetry. In general, its independent entries $M_\nu^{11}$, $M_\nu^{13}$, $M_\nu^{22}$, and $M_\nu^{33}$ can be complex, with their phases arising from the Yukawa couplings, scalar vacuum expectation values, and the complex Clebsch--Gordan coefficients of the $A_4$ group. However, when the four independent elements of $M_\nu$ are real, Eq.~(\ref{eq:Mnu_charged_basis}) gives
\begin{equation}
(\widehat M_\nu)_{11},\,
(\widehat M_\nu)_{23}\in\mathbb R,
\qquad
(\widehat M_\nu)_{12}^{*}
=(\widehat M_\nu)_{13},
\qquad
(\widehat M_\nu)_{22}^{*}
=(\widehat M_\nu)_{33}.
\label{eq:mutau_conditions}
\end{equation}
These conditions reproduce the $\mu$--$\tau$ reflection-symmetric texture of the mass matrix given in Eq.~(7). Thus, the real-parameter limit of the renormalizable neutrino sector provides the desired $\mu$--$\tau$ reflection-symmetric structure. A key consequence of this symmetry is the prediction of maximal atmospheric mixing, $\theta_{23}=\pi/4$, and maximal Dirac CP violation, $\delta=\pi/2$ or $3\pi/2$.

The reality of the independent elements of $M_\nu$ can be obtained by imposing a generalized CP symmetry\cite{Grimus2004b,Feruglio2013,Ding2013,Holthausen2013,King2014,Nishi2016,Ahn2013} on the Yukawa Lagrangian in Eq.~(8), together with the additional condition $\lambda_N^2=\lambda_N^3$. In this generalized CP transformation, the conventional CP operation is accompanied by an interchange of the second and third components of the $A_4$ triplets. Accordingly, the left-handed lepton doublets, right-handed neutrinos, and scalar triplets transform as
\begin{align}
(l_L^1,\,l_L^2,\,l_L^3)
&\xrightarrow{CP}
\big((l_L^1)^{CP},\,(l_L^3)^{CP},\,(l_L^2)^{CP}\big),
\nonumber\\
(N_R^1,\,N_R^2,\,N_R^3)
&\xrightarrow{CP}
\big((N_R^1)^{CP},\,(N_R^3)^{CP},\,(N_R^2)^{CP}\big),
\nonumber\\
(\Phi_1,\,\Phi_2,\,\Phi_3)
&\xrightarrow{CP}
(\Phi_1^\dagger,\,\Phi_3^\dagger,\,\Phi_2^\dagger),
\nonumber\\
(\chi_1,\,\chi_2,\,\chi_3)
&\xrightarrow{CP}
(\chi_1^\dagger,\,\chi_3^\dagger,\,\chi_2^\dagger).
\label{eq:generalized_CP}
\end{align}
The $A_4$-singlet fields transform under the conventional CP operation as
\begin{equation}
l_R^i\xrightarrow{CP}(l_R^i)^{CP},
\qquad
\eta_i\xrightarrow{CP}\eta_i^\dagger,
\qquad i=1,2,3.
\end{equation}

Invariance of the Yukawa Lagrangian under these generalized CP transformations requires the Yukawa couplings and scalar vacuum expectation values to be real. Additionally, imposing $\lambda_N^2=\lambda_N^3$ ensures that the independent elements of $M_\nu$ are real. Consequently, the conditions in Eq.~(\ref{eq:mutau_conditions}) are fulfilled. Although the parameters entering $M_\nu$ are real in this limit, $\widehat M_\nu$ retains complex entries due to the complex Clebsch--Gordan coefficients of the $A_4$ group.

While the generalized CP symmetry leads to $\mu$--$\tau$ reflection symmetry, relaxing the corresponding constraints allows this symmetry to be broken and permits deviations from the maximal predictions, particularly in the atmospheric mixing angle and the Dirac CP phase. The resulting phenomenological implications have been studied in detail in our previous work, Ref.~\cite{Chakrabarty2026}. However, the renormalizable framework considered here does not provide a viable mechanism for generating the observed baryon asymmetry of the Universe through leptogenesis. To investigate the possibility of realizing leptogenesis within the same framework, we consider two dimension-five operators allowed by the symmetries of the model. These non-renormalizable interactions modify the Dirac neutrino mass matrix and introduce additional CP-violating contributions, providing the ingredients necessary for generating a non-zero lepton asymmetry. The relevant dimension-five operators, allowed by the symmetries of the model, involve the left-handed lepton doublets $l_L$, the right-handed neutrinos $N_R$, the flavon triplet $\chi$, and the scalar doublet $\eta_1$. Their contribution to the Yukawa Lagrangian can be written as
\begin{equation}
\begin{aligned}
\mathcal{L}^{\mathrm{HD}}
={}&
\frac{\lambda_s}{\Lambda}
\left[(\overline{l_L}N_R)_{3_s}\cdot\chi\right]_1\eta_1
\
&+
\frac{\lambda_a}{\Lambda}
\left[(\overline{l_L}N_R)_{3_a}\cdot\chi\right]_1\eta_1
+\mathrm{h.c.},
\label{eq:HD_operators}
\end{aligned}
\end{equation}
where $\lambda_s$ and $\lambda_a$ are dimensionless couplings associated with the symmetric and antisymmetric triplet contractions, respectively, and $\Lambda$ denotes the scale of the higher-dimensional operators. After substituting the vacuum alignments $\langle\chi\rangle=(0,v_\chi,0)$ and $\langle\eta_1\rangle=v_\eta$, these operators generate additional contributions to the Dirac neutrino mass matrix. The resulting Dirac neutrino mass matrix, including
both renormalizable and higher-dimensional contributions,
takes the form
\begin{equation}
M_D' =
\begin{pmatrix}
v_\eta(\lambda_N^1+\lambda_N^2+\lambda_N^3)
& 0 &
\dfrac{(\lambda_s-\lambda_a)v_\chi v_\eta}{\Lambda}
\\[3mm]
0 &
v_\eta(\lambda_N^1+\omega^2\lambda_N^2+\omega\lambda_N^3)
& 0
\\[3mm]
\dfrac{(\lambda_s+\lambda_a)v_\chi v_\eta}{\Lambda}
& 0 &
v_\eta(\lambda_N^1+\omega\lambda_N^2+\omega^2\lambda_N^3)
\end{pmatrix}.
\label{eq:MD_modified}
\end{equation}

The light-neutrino mass matrix is obtained through the
Type-I seesaw mechanism,
\begin{equation}
M_\nu'=-M_D'M_R^{-1}M_D'^T.
\label{eq:Mnu_modified_seesaw}
\end{equation}
Using the modified Dirac mass matrix given in
Eq.~(\ref{eq:MD_modified}), together with the unchanged
right-handed Majorana mass matrix, the non-zero elements
of the resulting light-neutrino mass matrix are found to be
\begingroup
\small
\begin{align}
M_\nu'^{\,11}
&=-\frac{v_\eta^2}{m^2-(\lambda_\chi v_\chi)^2}
\Big[
m(\lambda_N^1+\lambda_N^2+\lambda_N^3)^2
-2\lambda_\chi v_\chi(\lambda_N^1+\lambda_N^2+\lambda_N^3)
\frac{(\lambda_s-\lambda_a)v_\chi}{\Lambda}
+m\left(\frac{(\lambda_s-\lambda_a)v_\chi}{\Lambda}\right)^2
\Big],
\\[2mm]
M_\nu'^{\,13}
&=\frac{v_\eta^2}{m^2-(\lambda_\chi v_\chi)^2}
\Big[
\lambda_\chi v_\chi(\lambda_N^1+\lambda_N^2+\lambda_N^3)
(\lambda_N^1+\omega\lambda_N^2+\omega^2\lambda_N^3)
+\lambda_\chi v_\chi
\frac{(\lambda_s-\lambda_a)(\lambda_s+\lambda_a)v_\chi^2}{\Lambda^2}
\nonumber\\
&\qquad
-m(\lambda_N^1+\lambda_N^2+\lambda_N^3)
\frac{(\lambda_s+\lambda_a)v_\chi}{\Lambda}
-m(\lambda_N^1+\omega\lambda_N^2+\omega^2\lambda_N^3)
\frac{(\lambda_s-\lambda_a)v_\chi}{\Lambda}
\Big],
\\[2mm]
M_\nu'^{\,22}
&=-\frac{v_\eta^2}{m}
(\lambda_N^1+\omega^2\lambda_N^2+\omega\lambda_N^3)^2,
\\[2mm]
M_\nu'^{\,33}
&=-\frac{v_\eta^2}{m^2-(\lambda_\chi v_\chi)^2}
\Big[
m(\lambda_N^1+\omega\lambda_N^2+\omega^2\lambda_N^3)^2
-2\lambda_\chi v_\chi(\lambda_N^1+\omega\lambda_N^2+\omega^2\lambda_N^3)
\frac{(\lambda_s+\lambda_a)v_\chi}{\Lambda}
+m\left(\frac{(\lambda_s+\lambda_a)v_\chi}{\Lambda}\right)^2
\Big].
\end{align}
\endgroup

Consequently, the modified light-neutrino mass matrix
retains the texture
\begin{equation}
M_\nu'=
\begin{pmatrix}
M_\nu'^{\,11}&0&M_\nu'^{\,13}\\
0&M_\nu'^{\,22}&0\\
M_\nu'^{\,13}&0&M_\nu'^{\,33}
\end{pmatrix}.
\label{eq:Mnu_corrected}
\end{equation}

The comparison of Eqs.~(18) and (32) shows that the dimension-five
operators preserve the texture of the light-neutrino mass matrix,
while modifying its non-zero elements. Consequently, the modified
neutrino mass matrix and the corresponding mixing angles can be
studied using the same numerical approach adopted for the
renormalizable model. Since the phenomenological analysis of
neutrino masses and lepton mixing has already been presented in
detail in Ref.~\cite{Chakrabarty2026}, we do not repeat it here.
Instead, we focus on the role of the dimension-five operators in
generating CP asymmetries in heavy-neutrino decays and the resulting
baryon asymmetry of the Universe through leptogenesis.

\section{Leptogenesis}
\label{sec:renormalizable_leptogenesis}

The implementation of the type-I seesaw mechanism in our model provides a natural framework to investigate the generation of the observed baryon asymmetry of the Universe through leptogenesis. In the early Universe, the out-of-equilibrium decay of the heavy right-handed Majorana neutrinos \(N_i\) into lepton and scalar fields can generate a nonzero lepton asymmetry through the interference between the tree-level and one-loop decay amplitudes. Since our model contains three scalar doublets, \(\eta_1,\eta_2,\eta_3\), the relevant decay channels are \(N_i\rightarrow \ell_L+\eta_a\) and their CP-conjugate processes \(N_i\rightarrow\overline{\ell_L}+\eta_a^\dagger\), where \(i,a=1,2,3\). We evaluate the CP asymmetry associated with each scalar channel separately, considering the three scalar doublets as distinct mass eigenstates and neglecting mixed-scalar loop contributions. The corresponding channel-dependent CP-asymmetry parameter is defined as

\begin{equation}
\epsilon_i^{(a)}=
\frac{
\Gamma(N_i\rightarrow\ell_L+\eta_a)
-
\Gamma(N_i\rightarrow\overline{\ell_L}+\eta_a^\dagger)
}{
\Gamma(N_i\rightarrow\ell_L+\eta_a)
+
\Gamma(N_i\rightarrow\overline{\ell_L}+\eta_a^\dagger)
}.
\label{eq:epsilon_definition}
\end{equation}

Following the standard treatment of leptogenesis, the CP asymmetry
associated with the decay of \(N_i\) into the scalar channel
\(\eta_a\) can be expressed as\cite{Flanz1995,Covi1996,Plumacher1997,Buchmuller1998,Buchmuller2005}

\begin{equation}
\epsilon_i^{(a)}
=
\frac{1}{8\pi H_{ii}^{(a)}}
\sum_{j\neq i}
\operatorname{Im}\left[\left(H_{ij}^{(a)}\right)^2\right]
f(x_{ji}).
\label{eq:epsilon_individual}
\end{equation}
where \(\widetilde{Y}_D^{(a)}\) denotes the corresponding neutrino
Yukawa coupling matrix in the basis where the heavy right-handed
neutrino mass matrix is diagonal, and
\(H^{(a)}=\widetilde{Y}_D^{(a)\dagger}
\widetilde{Y}_D^{(a)}\). Here, \(x_{ji}=M_j^2/M_i^2\), with \(M_i\) and \(M_j\) denoting the masses of the heavy right-handed neutrinos. The loop function \(f(x)\), which incorporates the vertex and
self-energy contributions, is given by\cite{Giudice2004}
\begin{equation}
f(x)=\sqrt{x}\left[
\frac{1}{1-x}
+1-(1+x)\ln\left(\frac{1+x}{x}\right)
\right].
\label{eq:loop_function}
\end{equation}

We first examine leptogenesis in the renormalizable model, without
including contributions from higher-dimensional operators, to
determine whether it can generate a non-zero CP asymmetry. We then
consider the effects of the dimension-five interactions on the
CP asymmetries associated with heavy-neutrino decays. For both cases, the corresponding Yukawa coupling matrices
are used to calculate the CP asymmetries, as presented below.

\subsection{Leptogenesis without higher-dimensional operators}

For the leptogenesis analysis, the right-handed neutrino mass matrix
given in Eq.~(16) is expressed in its diagonal mass basis. It is
diagonalized according to
\begin{equation}
U_R^T M_R U_R
=
\operatorname{diag}(M_1,M_2,M_3),
\label{eq:MR_diagonal}
\end{equation}
where
\begin{equation}
U_R
=
\frac{1}{\sqrt{2}}
\begin{pmatrix}
1&0&1\\
0&\sqrt{2}&0\\
-1&0&1
\end{pmatrix}.
\label{eq:UR_leptogenesis}
\end{equation}
The corresponding heavy-neutrino masses are
\begin{equation}
M_1=m-\lambda_\chi v_\chi,
\qquad
M_2=m,
\qquad
M_3=m+\lambda_\chi v_\chi.
\label{eq:heavy_neutrino_masses}
\end{equation}
Here, the parameters entering the Majorana mass matrix are taken to
be real, and the heavy-neutrino masses are assumed to be positive.

The renormalizable neutrino Yukawa interactions in Eq.~(8) involve
three different scalar doublets. Accordingly, the corresponding
Yukawa coupling matrices in the original flavour basis can be written
as
\begin{equation}
\begin{aligned}
Y_D^{(1)}&=\lambda_N^1
\begin{pmatrix}1&0&0\\0&1&0\\0&0&1\end{pmatrix},
\qquad
Y_D^{(2)}=\lambda_N^2
\begin{pmatrix}1&0&0\\0&\omega^2&0\\0&0&\omega\end{pmatrix},
\qquad
Y_D^{(3)}=\lambda_N^3
\begin{pmatrix}1&0&0\\0&\omega&0\\0&0&\omega^2\end{pmatrix}.
\end{aligned}
\label{eq:YD_all}
\end{equation}

The Yukawa matrices in the heavy-neutrino mass basis are obtained
through
\begin{equation}
\widetilde{Y}_D^{(a)}=Y_D^{(a)}U_R.
\label{eq:YD_mass_basis_general}
\end{equation}
Using Eq.~(\ref{eq:UR_leptogenesis}), we obtain
\begin{equation}
\begin{aligned}
\widetilde{Y}_D^{(1)}&=\frac{\lambda_N^1}{\sqrt{2}}
\begin{pmatrix}1&0&1\\0&\sqrt{2}&0\\-1&0&1\end{pmatrix},
\qquad
\widetilde{Y}_D^{(2)}=\frac{\lambda_N^2}{\sqrt{2}}
\begin{pmatrix}1&0&1\\0&\sqrt{2}\omega^2&0\\-\omega&0&\omega\end{pmatrix},
\qquad
\widetilde{Y}_D^{(3)}=\frac{\lambda_N^3}{\sqrt{2}}
\begin{pmatrix}1&0&1\\0&\sqrt{2}\omega&0\\-\omega^2&0&\omega^2\end{pmatrix}.
\end{aligned}
\label{eq:Ytilde_all}
\end{equation}

For each scalar doublet, we define the corresponding Yukawa
combination as
\begin{equation}
H^{(a)}
=
\widetilde{Y}_D^{(a)\dagger}
\widetilde{Y}_D^{(a)}.
\label{eq:H_a_definition}
\end{equation}

Substituting the corresponding Yukawa coupling matrices, we obtain
$H^{(1)}=|\lambda_N^1|^2 I$,
$H^{(2)}=|\lambda_N^2|^2 I$, and
$H^{(3)}=|\lambda_N^3|^2 I$, where $I$ denotes the
$3\times3$ identity matrix. Thus, all three matrices are diagonal,
with vanishing off-diagonal elements. Consequently, the CP-odd
combinations $\operatorname{Im}[(H_{ij}^{(a)})^2]$ vanish for
$i\neq j$ and $a=1,2,3$. It therefore follows that the CP asymmetry
in each scalar decay channel is identically zero:
\begin{equation}
\epsilon_i^{(1)}
=
\epsilon_i^{(2)}
=
\epsilon_i^{(3)}
=
0.
\label{eq:epsilon_each_channel_zero}
\end{equation}

Thus, within the stated approximation, the renormalizable neutrino
Yukawa interactions of the present
$A_4\times Z_2\times Z_4$ framework do not generate a non-zero
CP asymmetry through the one-loop heavy-neutrino decay mechanism.

\subsection{Higher-dimensional contribution to leptogenesis}
\label{sec: higher_dimensional_leptogenesis}

The vanishing of the CP asymmetry in the renormalizable framework
motivates the inclusion of higher-dimensional contributions to the
neutrino sector. As discussed in the previous section, the
dimension-five operators modify the Dirac neutrino mass matrix
through additional contributions associated with the scalar
doublet $\eta_1$, while the renormalizable interactions involving
$\eta_2$ and $\eta_3$ remain unchanged. The resulting modified
Dirac mass matrix, $M_D'$, is given in Eq.~(26). In the following,
we investigate how these additional contributions affect the
CP asymmetries in heavy-neutrino decays and their implications
for the generation of the baryon asymmetry of the Universe
through leptogenesis.

Since the higher-dimensional operators couple exclusively to
$\eta_1$, the corresponding Yukawa matrix in the original flavour
basis is modified as
\begin{equation}
Y_D^{(1)\prime}
=
\lambda_N^1 I+
\frac{v_\chi}{\Lambda}
\begin{pmatrix}
0&0&\lambda_s-\lambda_a\\
0&0&0\\
\lambda_s+\lambda_a&0&0
\end{pmatrix},
\label{eq:YD1_prime}
\end{equation}
whereas the Yukawa matrices associated with $\eta_2$ and $\eta_3$
remain unchanged, i.e.,
\begin{equation}
Y_D^{(2)\prime}=Y_D^{(2)},
\qquad
Y_D^{(3)\prime}=Y_D^{(3)}.
\label{eq:YD23_prime}
\end{equation}

For convenience, we introduce the dimensionless parameters
\begin{equation}
P=\frac{v_\chi}{\Lambda}(\lambda_s-\lambda_a),
\qquad
Q=\frac{v_\chi}{\Lambda}(\lambda_s+\lambda_a).
\label{eq:P_Q_def}
\end{equation}
In terms of these parameters, the modified Yukawa matrix
associated with $\eta_1$ takes the form
\begin{equation}
Y_D^{(1)\prime}
=
\begin{pmatrix}
\lambda_N^1&0&P\\
0&\lambda_N^1&0\\
Q&0&\lambda_N^1
\end{pmatrix}.
\label{eq:YD1_PQ}
\end{equation}

The Yukawa matrices in the heavy-neutrino mass basis are obtained
using the transformation
\begin{equation}
\widetilde{Y}_D^{(a)\prime}
=
Y_D^{(a)\prime}U_R,
\end{equation}
where $U_R$ is given in Eq.~(37). For the scalar doublet $\eta_1$, we obtain
\begin{equation}
\widetilde{Y}_D^{(1)\prime}
=
\frac{1}{\sqrt{2}}
\begin{pmatrix}
\lambda_N^1-P&0&\lambda_N^1+P\\
0&\sqrt{2}\lambda_N^1&0\\
Q-\lambda_N^1&0&Q+\lambda_N^1
\end{pmatrix}.
\label{eq:Ytilde_eta1_prime}
\end{equation}

The other two Yukawa matrices retain their renormalizable forms:
\begin{equation}
\widetilde{Y}_D^{(2)}=\frac{\lambda_N^2}{\sqrt{2}}
\begin{pmatrix}1&0&1\\0&\sqrt{2}\omega^2&0\\-\omega&0&\omega\end{pmatrix},
\qquad
\widetilde{Y}_D^{(3)}=\frac{\lambda_N^3}{\sqrt{2}}
\begin{pmatrix}1&0&1\\0&\sqrt{2}\omega&0\\-\omega^2&0&\omega^2\end{pmatrix}.
\label{eq:Ytilde_eta23}
\end{equation}

The Hermitian Yukawa combinations associated with the three scalar
doublets are defined as
\begin{equation}
H^{(a)\prime}
=
\widetilde{Y}_D^{(a)\prime\dagger}
\widetilde{Y}_D^{(a)\prime}.
\label{eq:Ha_definition_HD}
\end{equation}

For $\eta_1$, using Eqs.~(49) and (51), we obtain
\begin{equation}
H^{(1)\prime}
=
\begin{pmatrix}
H_{11}^{(1)\prime}&0&H_{13}^{(1)\prime}\\
0&|\lambda_N^1|^2&0\\
H_{13}^{(1)\prime *}&0&H_{33}^{(1)\prime}
\end{pmatrix},
\label{eq:H1_prime}
\end{equation}
where
\begin{align}
H_{11}^{(1)\prime}
&=
\frac{1}{2}
\left(
|\lambda_N^1-P|^2+
|Q-\lambda_N^1|^2
\right),
\label{eq:H1_11_prime}
\\
H_{33}^{(1)\prime}
&=
\frac{1}{2}
\left(
|\lambda_N^1+P|^2+
|Q+\lambda_N^1|^2
\right),
\label{eq:H1_33_prime}
\\
H_{13}^{(1)\prime}
&=
\frac{1}{2}
\left[
(\lambda_N^1-P)^*(\lambda_N^1+P)
+
(Q-\lambda_N^1)^*(Q+\lambda_N^1)
\right].
\label{eq:H1_13_prime}
\end{align}
The corresponding combinations for $\eta_2$ and $\eta_3$ are
\begin{equation}
H^{(2)\prime}=|\lambda_N^2|^2 I,
\qquad
H^{(3)\prime}=|\lambda_N^3|^2 I.
\label{eq:H2_H3_full}
\end{equation}

It is evident from Eq.~(\ref{eq:H2_H3_full}) that the off-diagonal
elements of both $H^{(2)\prime}$ and $H^{(3)\prime}$ vanish.
Consequently, the corresponding CP-odd combinations
$\operatorname{Im}[(H_{ij}^{(2)\prime})^2]$ and
$\operatorname{Im}[(H_{ij}^{(3)\prime})^2]$ also vanish for $i\neq j$.
Therefore, the CP asymmetries associated with the $\eta_2$ and
$\eta_3$ decay channels are identically zero:
$\epsilon_i^{(2)}=\epsilon_i^{(3)}=0.$ Since only the Yukawa coupling matrix associated with $\eta_1$
receives contributions from the higher-dimensional operators, the
relevant off-diagonal elements of the Hermitian Yukawa combination
arise solely from $H^{(1)\prime}$. In particular, the only non-zero off-diagonal elements are
$H_{13}^{(1)\prime}\neq 0$ and
$H_{31}^{(1)\prime}=H_{13}^{(1)\prime *}$,
while all the remaining off-diagonal elements vanish. Consequently,
the relevant CP-violating contribution is governed by the term
$
\operatorname{Im}\left[(H_{13}^{(1)\prime})^2\right].$

Expanding the $13$ element of $H^{(1)\prime}$, we obtain
\[
H_{13}^{(1)\prime}
=
\frac{1}{2}\left(|Q|^2-|P|^2\right)
+i\left[
\operatorname{Im}\left((\lambda_N^1)^*P\right)
+
\operatorname{Im}\left(Q^*\lambda_N^1\right)
\right].
\]

Writing $H_{13}^{(1)\prime}
=\operatorname{Re}(H_{13}^{(1)\prime})
+i\operatorname{Im}(H_{13}^{(1)\prime})$, its real and imaginary
parts are
\[
\operatorname{Re}(H_{13}^{(1)\prime})
=
\frac{1}{2}\left(|Q|^2-|P|^2\right),
\qquad
\operatorname{Im}(H_{13}^{(1)\prime})
=
\operatorname{Im}\left((\lambda_N^1)^*P\right)
+
\operatorname{Im}\left(Q^*\lambda_N^1\right).
\]

Consequently, the relevant CP-violating invariant is
\begin{equation}
\begin{aligned}
\operatorname{Im}\left[(H_{13}^{(1)\prime})^2\right]
&=
2\operatorname{Re}(H_{13}^{(1)\prime})
\operatorname{Im}(H_{13}^{(1)\prime})
=
\left(|Q|^2-|P|^2\right)
\left[
\operatorname{Im}\left((\lambda_N^1)^*P\right)
+
\operatorname{Im}\left(Q^*\lambda_N^1\right)
\right].
\end{aligned}
\label{eq:Im_H13_squared_HD}
\end{equation}
This expression shows that the higher-dimensional contributions can
generate a non-zero CP-odd invariant through the relative complex
phases of the renormalizable and higher-dimensional couplings.
Since the off-diagonal elements of $H^{(2)}$ and $H^{(3)}$ vanish,
only the $\eta_1$ decay channel contributes to the CP asymmetry. Furthermore, since the only non-zero off-diagonal elements of
$H^{(1)\prime}$ are $H_{13}^{(1)\prime}$ and
$H_{31}^{(1)\prime}$, the CP asymmetries receive contributions
only from the interference between $N_1$ and $N_3$. Consequently, the CP asymmetries are obtained as follows. Consequently, the CP asymmetries receive contributions only from
the $\eta_1$ decay channel and are given by
\[
\epsilon_1^{(1)}
=
\frac{1}{8\pi H_{11}^{(1)\prime}}
\operatorname{Im}\left[\left(H_{13}^{(1)\prime}\right)^2\right]
f\left(\frac{M_3^2}{M_1^2}\right).
\]

Using Eqs.~(\ref{eq:H1_11_prime}) and
(\ref{eq:Im_H13_squared_HD}), we obtain

\begin{equation}
\epsilon_1^{(1)}
=
\frac{(|Q|^2-|P|^2)
\left[\operatorname{Im}\left((\lambda_N^1)^*P\right)
+\operatorname{Im}\left(Q^*\lambda_N^1\right)\right]}
{4\pi\left[|\lambda_N^1-P|^2+|Q-\lambda_N^1|^2\right]}
f\left(\frac{M_3^2}{M_1^2}\right).
\label{eq:epsilon1_explicit_HD}
\end{equation}

For the second heavy neutrino, the relevant off-diagonal elements
of $H^{(1)\prime}$ vanish. Hence,
\begin{equation}
\epsilon_2^{(1)}=0.
\label{eq:epsilon2_HD}
\end{equation}

Similarly, the asymmetry generated by the decay of $N_3$
in the $\eta_1$ channel is
\[
\epsilon_3^{(1)}
=
\frac{1}{8\pi H_{33}^{(1)\prime}}
\operatorname{Im}\left[\left(H_{31}^{(1)\prime}\right)^2\right]
f\left(\frac{M_1^2}{M_3^2}\right).
\]

Using $H_{31}^{(1)\prime}=(H_{13}^{(1)\prime})^*$, we have
\[
\operatorname{Im}\left[\left(H_{31}^{(1)\prime}\right)^2\right]
=
-\operatorname{Im}\left[\left(H_{13}^{(1)\prime}\right)^2\right].
\]
Therefore,
\[
\epsilon_3^{(1)}
=
-\frac{1}{8\pi H_{33}^{(1)\prime}}
\operatorname{Im}\left[\left(H_{13}^{(1)\prime}\right)^2\right]
f\left(\frac{M_1^2}{M_3^2}\right).
\]

Substituting the corresponding expressions for
$H_{33}^{(1)\prime}$ and
$\operatorname{Im}\left[(H_{13}^{(1)\prime})^2\right]$, we obtain
\begin{equation}
\epsilon_3^{(1)}
=
-\frac{(|Q|^2-|P|^2)
\left[\operatorname{Im}\left((\lambda_N^1)^*P\right)
+\operatorname{Im}\left(Q^*\lambda_N^1\right)\right]}
{4\pi\left[|\lambda_N^1+P|^2+|Q+\lambda_N^1|^2\right]}
f\left(\frac{M_1^2}{M_3^2}\right).
\label{eq:epsilon3_explicit_HD}
\end{equation}
The above expressions demonstrate that the higher-dimensional
operators can generate non-zero CP asymmetries in the $\eta_1$
channel through the decays of $N_1$ and $N_3$, whereas the
asymmetry associated with $N_2$ remains zero.

Finally, in the limit $\lambda_s=\lambda_a=0$, we have $P=Q=0$.
Consequently, $\operatorname{Im}[(H_{13}^{(1)\prime})^2]=0$, and
all the CP asymmetries vanish, i.e.,
$\epsilon_1^{(1)}=\epsilon_2^{(1)}=\epsilon_3^{(1)}=0$.
Thus, the non-zero CP asymmetry originates from the higher-dimensional
neutrino interactions, which modify the Yukawa structure associated
with $\eta_1$ and introduce the CP-violating combinations required
for leptogenesis.

For the numerical analysis, it is convenient to express the complex
parameters $P$ and $Q$ in terms of their respective magnitudes and
phases. We therefore consider
\begin{equation}
P=p e^{i\phi_P},
\qquad
Q=q e^{i\phi_Q},
\label{eq:P_Q_polar}
\end{equation}
where $p$ and $q$ denote the magnitudes of $P$ and $Q$,
respectively, while $\phi_P$ and $\phi_Q$ are their corresponding
phases. Furthermore, we consider the renormalizable Yukawa
coupling $\lambda_N^1$ to be real and positive. Substituting
these parameterisations into Eqs.~(\ref{eq:epsilon1_explicit_HD})
and (\ref{eq:epsilon3_explicit_HD}), we obtain the following
simplified expressions for the CP asymmetries:

\begin{equation}
\epsilon_1^{(1)}
=
\frac{(q^2-p^2)\lambda_N^1
(p\sin\phi_P-q\sin\phi_Q)}
{4\pi\left[
2(\lambda_N^1)^2+p^2+q^2
-2\lambda_N^1(p\cos\phi_P+q\cos\phi_Q)
\right]}
f\left(\frac{M_3^2}{M_1^2}\right).
\label{eq:epsilon1_polar}
\end{equation}

Similarly, the CP asymmetry generated through the decay of
the third heavy Majorana neutrino, $N_3$, is given by

\begin{equation}
\epsilon_3^{(1)}
=
\frac{(p^2-q^2)\lambda_N^1
(p\sin\phi_P-q\sin\phi_Q)}
{4\pi\left[
2(\lambda_N^1)^2+p^2+q^2
+2\lambda_N^1(p\cos\phi_P+q\cos\phi_Q)
\right]}
f\left(\frac{M_1^2}{M_3^2}\right).
\label{eq:epsilon3_polar}
\end{equation}

The lepton asymmetry produced by the CP-violating decays of the heavy Majorana neutrinos is partially converted into a baryon asymmetry through electroweak sphaleron transitions. Accordingly, the resulting baryon-to-entropy ratio is given by\cite{Harvey1990,Engelhard2007a,Engelhard2007b}
\[
Y_B=-1.48\times10^{-3}\sum_i\epsilon_i^{(1)}\eta_{ii}.
\]
Since \(\epsilon_2^{(1)}=0\), this expression reduces to
\[
Y_B=-1.48\times10^{-3}
\left[
\epsilon_1^{(1)}\eta_{11}
+\epsilon_3^{(1)}\eta_{33}
\right],
\]
where \(\eta_{11}\) and \(\eta_{33}\) are the corresponding efficiency factors. The efficiency factor associated with the
decay of $N_i$ is given by\cite{Giudice2004}
\[
\frac{1}{\eta_{ii}}
\approx
\frac{3.3\times10^{-3}\,\mathrm{eV}}
{\widetilde m_i^{(1)}}
+
\left(
\frac{\widetilde m_i^{(1)}}
{0.55\times10^{-3}\,\mathrm{eV}}
\right)^{1.16},
\]
where the effective washout mass parameter is defined as
\[
\widetilde m_i^{(1)}
=
\frac{v_\eta^2}{M_i}H_{ii}^{(1)},
\qquad M_i<10^{14}\,\mathrm{GeV}.
\]
For the two heavy Majorana neutrinos contributing to the CP asymmetry, we therefore obtain
\[
\widetilde m_1^{(1)}
=\frac{v_\eta^2}{2M_1}
\left[
|\lambda_N^1-P|^2+
|Q-\lambda_N^1|^2
\right],
\]
and
\[
\widetilde m_3^{(1)}
=\frac{v_\eta^2}{2M_3}
\left[
|\lambda_N^1+P|^2+
|Q+\lambda_N^1|^2
\right].
\]

Substituting the above expressions into the efficiency-factor
formula, we obtain
\begin{equation}
\frac{1}{\eta_{11}}
\approx
\frac{3.3\times10^{-3}\,\mathrm{eV}}
{\widetilde m_1^{(1)}}
+
\left(
\frac{\widetilde m_1^{(1)}}
{0.55\times10^{-3}\,\mathrm{eV}}
\right)^{1.16},
\end{equation}
and
\begin{equation}
\frac{1}{\eta_{33}}
\approx
\frac{3.3\times10^{-3}\,\mathrm{eV}}
{\widetilde m_3^{(1)}}
+
\left(
\frac{\widetilde m_3^{(1)}}
{0.55\times10^{-3}\,\mathrm{eV}}
\right)^{1.16}.
\end{equation}


\section{Numerical analysis and results}

To investigate whether the higher-dimensional operators introduced
in our framework can account for the observed baryon asymmetry of
the Universe, we perform a numerical scan over the parameter space
associated with these operators. The parameter space is explored through a random scan over
$|\lambda_s|$, $|\lambda_a|$, $\phi_s$, $\phi_a$, and
$v_\chi/\Lambda$. We consider the ranges
$0.01\leq|\lambda_s|,|\lambda_a|\leq1$,
$0\leq\phi_s,\phi_a\leq2\pi$, and
$10^{-3}\leq v_\chi/\Lambda\leq0.3$.
For each sampled parameter point, we calculate the
corresponding CP asymmetries, washout masses, efficiency
factors, and the resulting baryon-to-entropy ratio.
The parameter points are then examined by comparing the
calculated baryon asymmetry with its observed value,
$Y_B^{\mathrm{obs}}\simeq8.7\times10^{-11}$. In the present analysis, we adopt
the $\eta_1$-channel-dominance approximation and consider the
contributions arising from the decays of $N_1$ and $N_3$, since
the CP asymmetry associated with $N_2$ vanishes in this framework.

For the numerical analysis, we fix the heavy right-handed neutrino
mass spectrum to
$M_1=5\times10^{13}\,\mathrm{GeV}$,
$M_2=3\times10^{13}\,\mathrm{GeV}$, and
$M_3=10^{13}\,\mathrm{GeV}$. The vacuum expectation value entering the neutrino Dirac
mass matrix is taken to be $v_\eta=174\,\mathrm{GeV}$,
corresponding to the electroweak symmetry-breaking scale
in the convention $v_{\mathrm{EW}}/\sqrt{2}\simeq174\,\mathrm{GeV}$,
where $v_{\mathrm{EW}}\simeq246\,\mathrm{GeV}$. Following the seesaw-based estimate
$\lambda_N^1\simeq\sqrt{m_\nu M_R}/v_\eta$, with
$m_\nu\simeq0.05\,\mathrm{eV}$ and a characteristic heavy
Majorana mass scale $M_R=3\times10^{13}\,\mathrm{GeV}$,
we obtain $\lambda_N^1\simeq0.22$. Accordingly, we take
$\lambda_N^1=0.22$ as a real benchmark value.

The higher-dimensional contributions are parametrised as
$\lambda_s=|\lambda_s|e^{i\phi_s}$ and
$\lambda_a=|\lambda_a|e^{i\phi_a}$, where
$|\lambda_s|$, $|\lambda_a|$, $\phi_s$, and $\phi_a$
are varied in the numerical scan. We also vary the ratio
$v_\chi/\Lambda$, where $v_\chi$ denotes the flavon vacuum
expectation value and $\Lambda$ is the cutoff scale of the
effective operators. The parameters entering the modified
Yukawa matrix are defined as
$P=(v_\chi/\Lambda)(\lambda_s-\lambda_a)$ and
$Q=(v_\chi/\Lambda)(\lambda_s+\lambda_a)$.
Expressing these parameters in polar form as
$P=pe^{i\phi_P}$ and $Q=qe^{i\phi_Q}$, the scan identifies
a representative point corresponding to
$|\lambda_s|=0.235639$, $|\lambda_a|=0.281824$,
$\phi_s=5.80571$, $\phi_a=4.37284$, and
$v_\chi/\Lambda=0.155701$. The corresponding magnitudes
and phases of $P$ and $Q$ are found to be
$p=0.0531870$, $q=0.0609449$,
$\phi_P=0.479030$, and $\phi_Q=-1.27147$,
respectively, with all phases expressed in radians.

The CP asymmetries are evaluated using the loop function
given in Eq.~(35), with $x=M_j^2/M_i^2$ for the
corresponding heavy-neutrino decay channels. For the
adopted mass spectrum, the relevant arguments are
$M_3^2/M_1^2=0.04$ and $M_1^2/M_3^2=25$.
Substituting the benchmark values into the expressions for the CP
asymmetries, we obtain
$\epsilon_1^{(1)}=-4.6272\times10^{-6}$ and
$\epsilon_3^{(1)}=2.9831\times10^{-6}$. The efficiency factors are evaluated using the approximate
efficiency prescription
\[
\eta_{ii}=
\left[
\frac{3.3\times10^{-3}\,\mathrm{eV}}
{\widetilde m_i^{(1)}}
+
\left(
\frac{\widetilde m_i^{(1)}}
{0.55\times10^{-3}\,\mathrm{eV}}
\right)^{1.16}
\right]^{-1},
\]
where the effective washout masses are defined as
$\widetilde m_i^{(1)}=v_\eta^2 H_{ii}^{(1)}/M_i$.
Using the diagonal elements of
$H^{(1)}=\widetilde Y_D^{(1)\dagger}\widetilde Y_D^{(1)}$,
we obtain $\widetilde m_1^{(1)}=2.2606\times10^{-2}\,\mathrm{eV}$
and $\widetilde m_3^{(1)}=1.9985\times10^{-1}\,\mathrm{eV}$,
corresponding to the efficiency factors
$\eta_{11}=1.3399\times10^{-2}$ and
$\eta_{33}=1.0715\times10^{-3}$, respectively.

The baryon-to-entropy ratio is then calculated using
$Y_B=-1.48\times10^{-3}\sum_i\epsilon_i^{(1)}\eta_{ii}$.
Since $\epsilon_2^{(1)}=0$, only the contributions from $N_1$
and $N_3$ remain. Substituting the corresponding CP asymmetries
and efficiency factors, we obtain
\begin{equation}
Y_B=8.7027\times10^{-11}.
\label{eq:baryon_asymmetry_final}
\end{equation}
This value is in excellent agreement with the observed
baryon-to-entropy ratio,
$Y_B^{\mathrm{obs}}\simeq8.7\times10^{-11}$.
Thus, the numerical analysis demonstrates that the higher-dimensional
operators can generate a baryon asymmetry of the observed order
of magnitude for an appropriate choice of their magnitudes and
CP-violating phases.

\begin{figure}[H]
    \centering
    \includegraphics[width=0.85\textwidth]{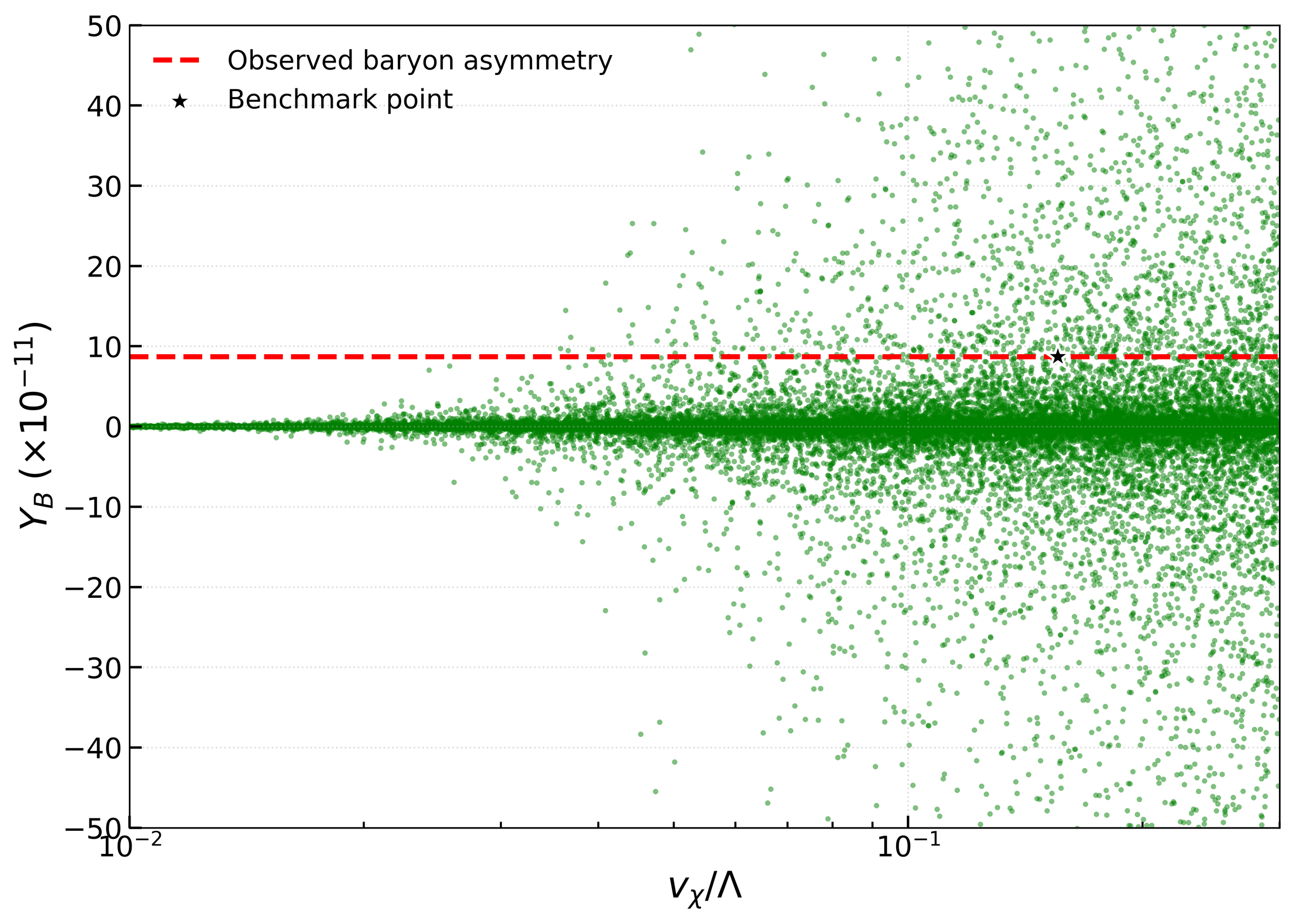}
    \caption{Variation of the baryon-to-entropy ratio $Y_B$
    with the flavon-to-cutoff scale ratio $v_\chi/\Lambda$,
    obtained from a random scan over the parameter space of
    the higher-dimensional operators. The horizontal axis
    represents $v_\chi/\Lambda$, varied over the range
    $10^{-3}\leq v_\chi/\Lambda\leq 0.3$, while the vertical
    axis shows $Y_B$ in units of $10^{-11}$. The green points
    represent the calculated values of $Y_B$ for different
    choices of the magnitudes and phases of $\lambda_s$ and
    $\lambda_a$. The red dashed horizontal line indicates
    the observed baryon-to-entropy ratio,
    $Y_B^{\mathrm{obs}}\simeq 8.7\times10^{-11}$, and the
    black star denotes the benchmark point
    $v_\chi/\Lambda=0.155701$, which gives
    $Y_B=8.7027\times10^{-11}$.}
    \label{fig:YB_vchi_scan}
\end{figure}

As can be seen from Fig.~\ref{fig:YB_vchi_scan}, the baryon-to-entropy ratio exhibits a considerable variation with the flavon-to-cutoff scale ratio \(v_\chi/\Lambda\). For relatively small values of this ratio, the predicted baryon asymmetry remains close to zero, whereas a wider distribution of values is obtained as \(v_\chi/\Lambda\) increases. This behaviour reflects the increasing contribution of the dimension-five operators to the modified Yukawa structure through the parameters \(P\) and \(Q\), defined in Eq.~(46). The resulting CP asymmetries, given by Eqs.~(62) and (63), together with the corresponding washout and efficiency factors, determine the final baryon asymmetry through Eq.~(66). The scatter points appear on both sides of zero, indicating that the sign of the generated baryon asymmetry depends on the magnitudes and relative CP-violating phases of the couplings \(\lambda_s\) and \(\lambda_a\). The red dashed line represents the observed baryon-to-entropy ratio, \(Y_B^{\mathrm{obs}}\simeq 8.7\times10^{-11}\). Notably, the benchmark point indicated by the black star, corresponding to \(v_\chi/\Lambda=0.155701\), yields \(Y_B=8.7027\times10^{-11}\), in excellent agreement with the observed value. This result demonstrates that the higher-dimensional operators provide a viable source of CP violation capable of generating the observed baryon asymmetry within the considered parameter space.

\begin{figure}[H]
    \centering
    \includegraphics[width=0.85\textwidth]{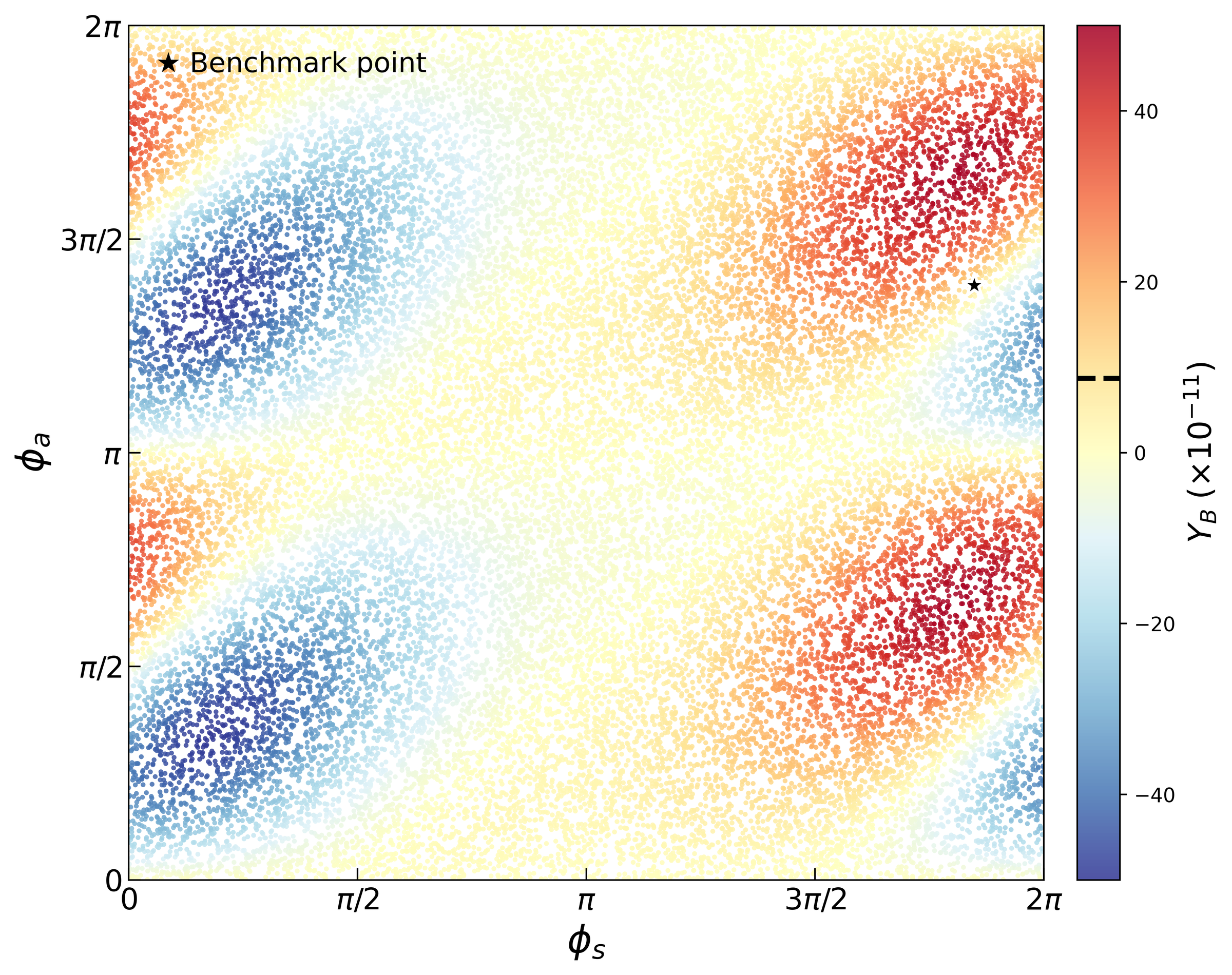}
    \caption{Variation of the baryon-to-entropy ratio $Y_B$ in the
    $(\phi_s,\phi_a)$ phase plane. The phases $\phi_s$ and $\phi_a$
    of the couplings $\lambda_s$ and $\lambda_a$, respectively,
    are varied over the interval $[0,2\pi]$, while their magnitudes
    and the ratio $v_\chi/\Lambda$ are fixed at their benchmark
    values. The colour gradient represents the magnitude and sign
    of the predicted baryon-to-entropy ratio, expressed in units
    of $10^{-11}$. The black star indicates the benchmark point,
    which reproduces the observed baryon-to-entropy ratio
    $Y_B=8.7027\times10^{-11}$.}
    \label{fig:YB_phase_scan}
\end{figure}

Figure~\ref{fig:YB_phase_scan} shows the variation of the baryon-to-entropy ratio $Y_B$ in the $(\phi_s,\phi_a)$ phase plane, where $\phi_s$ and $\phi_a$ denote the phases of the higher-dimensional couplings $\lambda_s$ and $\lambda_a$, respectively. In this analysis, the magnitudes of these couplings and the ratio $v_\chi/\Lambda$ are fixed at their benchmark values, while the two phases are varied independently over the interval $[0,2\pi]$. The colour gradient represents the magnitude and sign of the resulting baryon asymmetry in units of $10^{-11}$. As evident from the figure, $Y_B$ exhibits a strong dependence on the CP-violating phases, with different regions of the phase plane yielding positive, negative, and nearly vanishing values. This behaviour reflects the dependence of the CP asymmetries generated by the higher-dimensional operators on the complex phases of $\lambda_s$ and $\lambda_a$. The black star indicates the benchmark point, $(\phi_s,\phi_a)=(5.8057,4.3728)$, for which the calculated baryon-to-entropy ratio is $Y_B=8.7027\times10^{-11}$, in excellent agreement with the observed value. Thus, the figure demonstrates that an appropriate choice of the CP-violating phases can reproduce the observed baryon asymmetry within the considered framework.

\begin{figure}[H]
    \centering
    \includegraphics[width=0.85\textwidth]{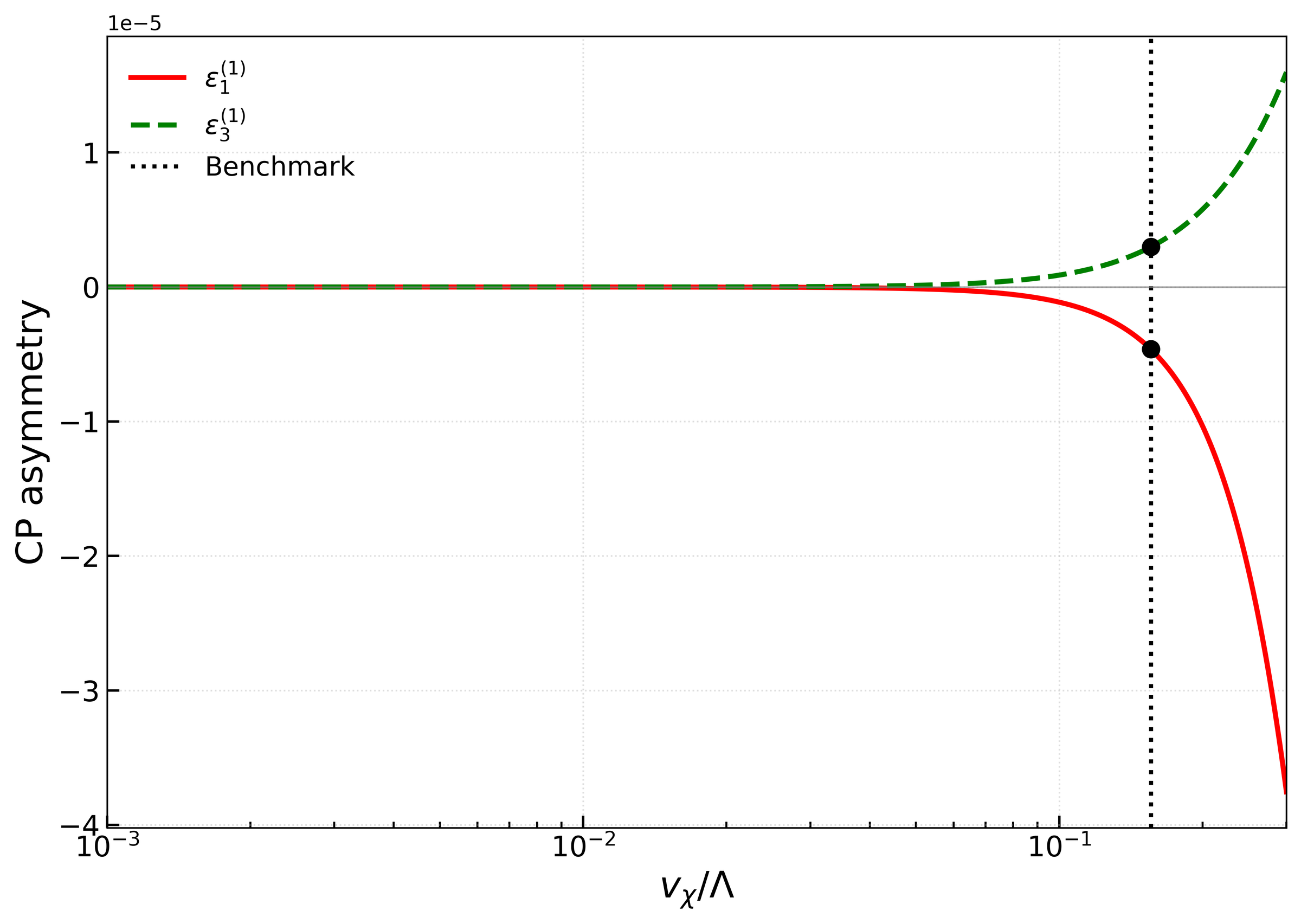}
    \caption{Variation of the CP asymmetries $\epsilon_1^{(1)}$
    (red solid curve) and $\epsilon_3^{(1)}$ (green dashed curve)
    with the flavon-to-cutoff scale ratio $v_\chi/\Lambda$.
    All other parameters are fixed at their benchmark values.
    The black dotted vertical line indicates the benchmark value
    $v_\chi/\Lambda=0.155701$, and the black circular markers
    represent the corresponding CP asymmetries,
    $\epsilon_1^{(1)}=-4.6272\times10^{-6}$ and
    $\epsilon_3^{(1)}=2.9831\times10^{-6}$.}
    \label{fig:CP_vchi_scan}
\end{figure}

Figure~\ref{fig:CP_vchi_scan} illustrates the variation of the CP asymmetries $\epsilon_1^{(1)}$ and $\epsilon_3^{(1)}$ with the flavon-to-cutoff scale ratio $v_\chi/\Lambda$, while all the other parameters are fixed at their benchmark values. As can be seen from the figure, both CP asymmetries remain negligibly small for relatively small values of $v_\chi/\Lambda$. This behaviour can be understood from the suppression of the contributions of the dimension-five operators in this limit. As the ratio increases, the magnitudes of the CP asymmetries increase, indicating the growing influence of the higher-dimensional operators on the modified Yukawa structure. An important feature of the figure is that $\epsilon_1^{(1)}$ and $\epsilon_3^{(1)}$ have opposite signs throughout the displayed range. Consequently, the asymmetries generated through the decays of $N_1$ and $N_3$ contribute oppositely to the final baryon asymmetry. At the benchmark value $v_\chi/\Lambda=0.155701$, the corresponding CP asymmetries are $\epsilon_1^{(1)}=-4.6272\times10^{-6}$ and $\epsilon_3^{(1)}=2.9831\times10^{-6}$. These values demonstrate that the higher-dimensional operators generate non-zero CP asymmetries in both $N_1$ and $N_3$ decays. However, their relative contributions to the final baryon asymmetry are determined not only by the CP asymmetries but also by the corresponding washout and efficiency factors.

\begin{figure}[H]
    \centering
    \includegraphics[width=0.85\textwidth]{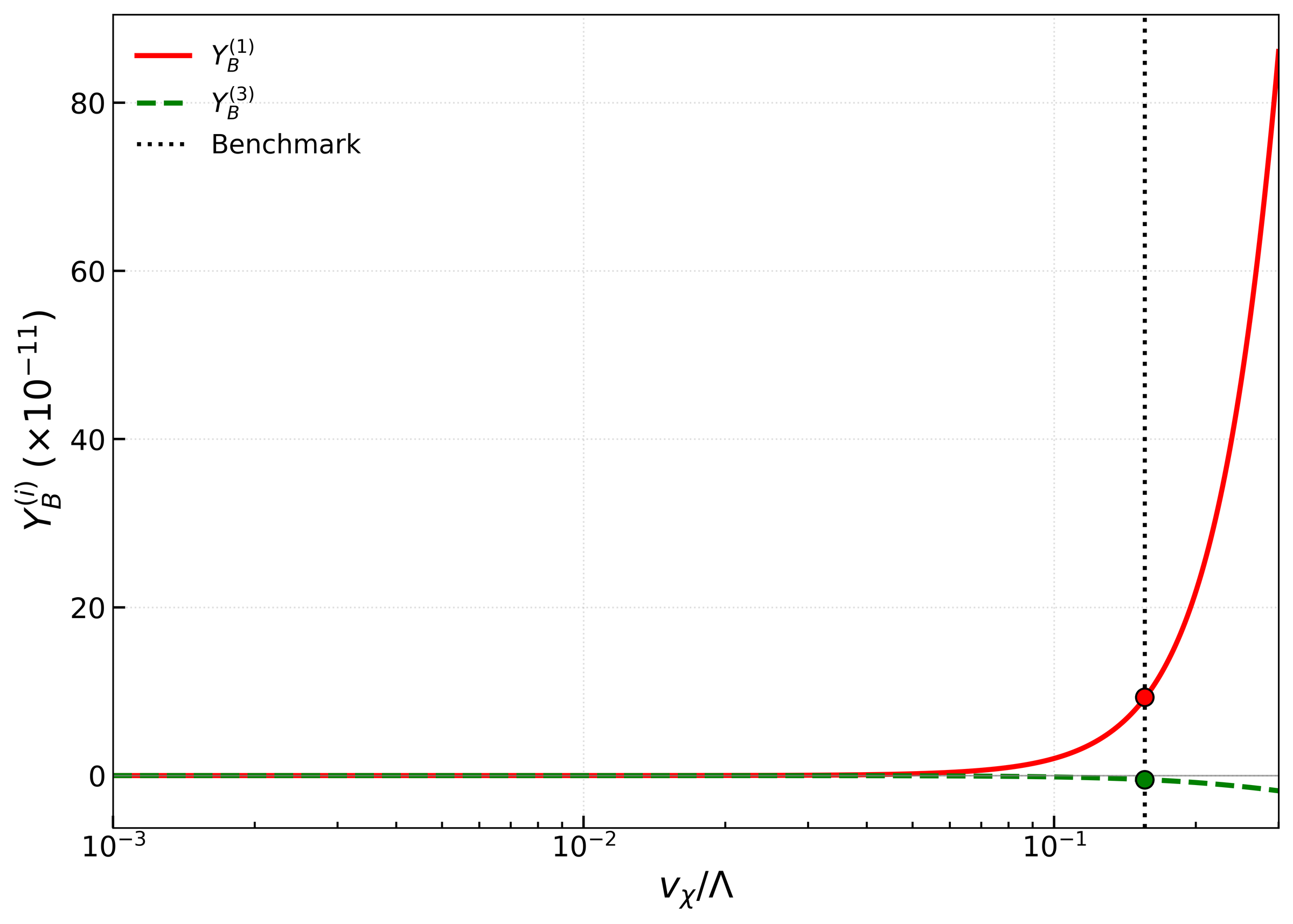}
    \caption{Individual contributions of the $N_1$ and $N_3$
    decays to the baryon-to-entropy ratio as functions of the
    flavon-to-cutoff scale ratio $v_\chi/\Lambda$. The red solid
    curve represents $Y_B^{(1)}$, while the green dashed curve
    represents $Y_B^{(3)}$. The black dotted vertical line
    indicates the benchmark value $v_\chi/\Lambda=0.155701$,
    and the circular markers denote the corresponding
    contributions, $Y_B^{(1)}\simeq9.18\times10^{-11}$ and
    $Y_B^{(3)}\simeq-4.73\times10^{-12}$.}
    \label{fig:YB_individual}
\end{figure}

Figure~\ref{fig:YB_individual} shows the individual contributions of the $N_1$ and $N_3$ decays to the baryon-to-entropy ratio as functions of the flavon-to-cutoff scale ratio $v_\chi/\Lambda$. The red solid curve represents the contribution $Y_B^{(1)}$, while the green dashed curve corresponds to $Y_B^{(3)}$. For relatively small values of $v_\chi/\Lambda$, both contributions remain close to zero. As the ratio increases, the contribution from $N_1$ grows significantly and becomes positive, whereas the contribution from $N_3$ remains negative and increases in magnitude more gradually. At the benchmark value $v_\chi/\Lambda=0.155701$, the individual contributions are approximately $Y_B^{(1)}=9.18\times10^{-11}$ and $Y_B^{(3)}=-4.73\times10^{-12}$. This clearly indicates that the contribution from $N_1$ dominates the final baryon asymmetry, while the contribution from $N_3$ partially compensates it. The sum of these two contributions yields $Y_B=8.7027\times10^{-11}$, in agreement with the observed value. Therefore, although both $N_1$ and $N_3$ decays generate non-zero CP asymmetries, their respective contributions to the final baryon asymmetry are significantly different because of the combined effects of the CP asymmetries and the corresponding washout and efficiency factors.

\begin{figure}[H]
    \centering
    \includegraphics[width=0.85\textwidth]{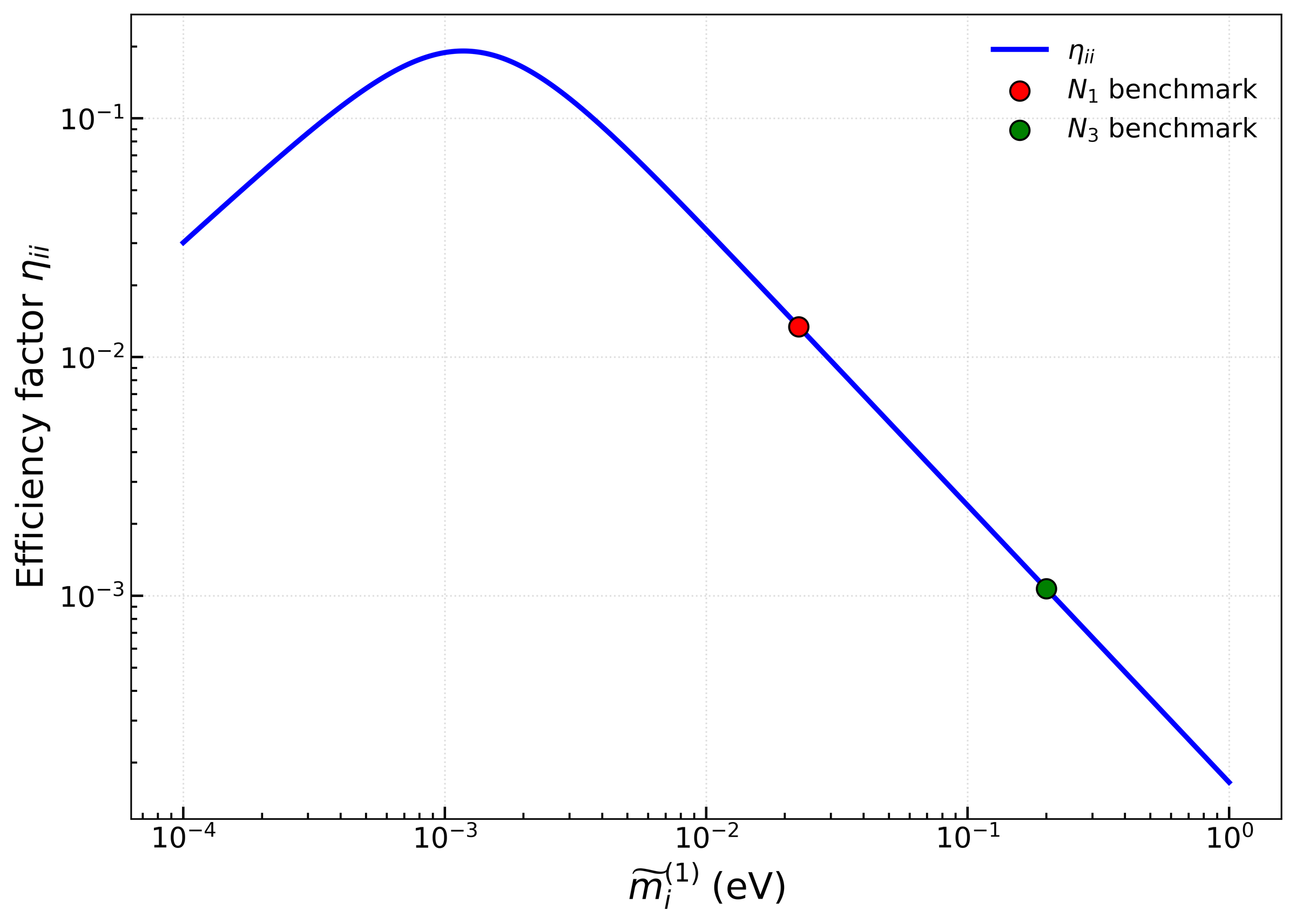}
    \caption{Variation of the efficiency factor $\eta_{ii}$ with
    the effective washout mass $\widetilde m_i^{(1)}$.
    The blue solid curve represents the efficiency factor
    obtained using Eqs.~(64) and (65), while the red and green circular
    markers denote the benchmark values corresponding to
    $N_1$ and $N_3$, respectively. The benchmark points are
    $(\widetilde m_1^{(1)},\eta_{11})
    =(2.2606\times10^{-2}\,\mathrm{eV},
    1.3399\times10^{-2})$ and
    $(\widetilde m_3^{(1)},\eta_{33})
    =(1.9985\times10^{-1}\,\mathrm{eV},
    1.0715\times10^{-3})$.}
    \label{fig:efficiency_washout}
\end{figure}

Figure~\ref{fig:efficiency_washout} displays the variation of the efficiency factor $\eta_{ii}$ with the effective washout mass $\widetilde m_i^{(1)}$, as obtained from Eqs.~(64) and (65). The blue solid curve illustrates the dependence of the efficiency factor on the washout mass, while the red and green markers indicate the benchmark values corresponding to $N_1$ and $N_3$, respectively. As evident from the figure, the efficiency factor initially increases with the washout mass, reaches a maximum, and subsequently decreases as the washout mass becomes larger. This behaviour reflects the interplay between the generation of the lepton asymmetry and its erasure through washout processes. For the chosen benchmark parameters, the effective washout masses are $\widetilde m_1^{(1)}=2.2606\times10^{-2}\,\mathrm{eV}$ and $\widetilde m_3^{(1)}=1.9985\times10^{-1}\,\mathrm{eV}$, yielding efficiency factors $\eta_{11}=1.3399\times10^{-2}$ and $\eta_{33}=1.0715\times10^{-3}$, respectively. The substantially smaller efficiency factor associated with $N_3$ indicates stronger washout of the asymmetry generated through its decays. Consequently, despite having a non-zero CP asymmetry, the contribution of $N_3$ to the final baryon asymmetry is suppressed relative to that of $N_1$. This explains the dominance of the $N_1$ contribution observed in Fig.~\ref{fig:YB_individual}.

\section{Summary and discussion}
\label{sec:summary}

One of the important unresolved questions in particle physics and
cosmology is the origin of the observed baryon asymmetry of the
Universe. Leptogenesis provides an attractive mechanism to address
this problem by generating a lepton asymmetry through the
CP-violating out-of-equilibrium decays of heavy Majorana neutrinos,
which is subsequently converted into a baryon asymmetry through
electroweak sphaleron processes. In this work, we investigate the
possibility of realizing leptogenesis within a flavour framework
based on the Standard Model gauge group
$SU(2)_L\times U(1)_Y$, supplemented by the discrete symmetries
$A_4\times Z_2\times Z_4$, and incorporating the type-I seesaw
mechanism. In the renormalizable framework, without including higher-dimensional
operators, the generalized CP-symmetric limit leads to a
light-neutrino mass matrix exhibiting $\mu$--$\tau$ reflection
symmetry. This gives rise to the characteristic predictions
$\theta_{23}=\pi/4$ and $\delta=\pi/2$ or $3\pi/2$, while allowing
a non-zero reactor mixing angle $\theta_{13}$. However, the
renormalizable neutrino Yukawa interactions do not generate a
non-zero CP asymmetry in heavy-neutrino decays. To overcome this limitation, we consider two symmetry-allowed
dimension-five operators involving the left-handed lepton doublets
$l_L$, the right-handed neutrinos $N_R$, the $A_4$ triplet flavon
$\chi$, and the scalar doublet $\eta_1$. These operators correspond to the symmetric and
antisymmetric contractions of the $A_4$ triplets and modify the
Dirac neutrino Yukawa structure by introducing additional
CP-violating contributions, without requiring any additional
flavon multiplets. These contributions provide the necessary
ingredients for generating the observed baryon asymmetry through
leptogenesis.

We first demonstrate that the CP asymmetries associated with the
individual scalar decay channels vanish in the renormalizable limit.
This follows from the diagonal structure of the corresponding
Hermitian Yukawa combinations in the heavy Majorana neutrino mass
basis, which leads to vanishing CP-odd interference terms. The
inclusion of the dimension-five operators modifies the Yukawa
coupling matrix associated with $\eta_1$, introducing a non-zero
off-diagonal element connecting the first and third heavy Majorana
neutrinos. Consequently, a non-vanishing CP-odd invariant,
$\operatorname{Im}\left[\left(H_{13}^{(1)\prime}\right)^2\right]$, is generated through the
relative complex phases of the renormalizable and higher-dimensional
couplings. We find that only the $\eta_1$ decay channel contributes
to the CP asymmetry within the considered one-loop framework, with
non-zero contributions arising from the decays of $N_1$ and $N_3$,
while the asymmetry associated with $N_2$ remains zero. In the
limit where the dimension-five couplings vanish, the CP asymmetries
also vanish, recovering the renormalizable result.

To investigate the generation of the baryon asymmetry, we perform
a numerical analysis using the full one-loop loop function and the
approximate efficiency-factor prescription adopted from Ref.~\cite{Giudice2004}.
In the present analysis, we consider an $\eta_1$-channel-dominance
approximation, retaining the contributions from the decays of
$N_1$ and $N_3$ while neglecting the contributions of the other
scalar channels to the decay widths and washout dynamics. For the
benchmark heavy Majorana neutrino masses
$M_1=5\times10^{13}\,\mathrm{GeV}$,
$M_2=3\times10^{13}\,\mathrm{GeV}$, and
$M_3=10^{13}\,\mathrm{GeV}$, together with
$\lambda_N^1=0.22$, we identify a representative parameter point
that reproduces the observed baryon asymmetry. The corresponding
CP asymmetries are
$\epsilon_1^{(1)}=-4.6272\times10^{-6}$ and
$\epsilon_3^{(1)}=2.9831\times10^{-6}$.
Although the two asymmetries have opposite signs, their
contributions to the final baryon asymmetry are unequal because
of the different washout strengths and efficiency factors
associated with the two heavy neutrinos.

For the representative benchmark point, the effective washout
masses are obtained as
$\widetilde{m}_1^{(1)}=2.2606\times10^{-2}\,\mathrm{eV}$ and
$\widetilde{m}_3^{(1)}=1.9985\times10^{-1}\,\mathrm{eV}$,
yielding the corresponding efficiency factors
$\eta_{11}=1.3399\times10^{-2}$ and
$\eta_{33}=1.0715\times10^{-3}$.
Consequently, the contribution from $N_1$ dominates the final
baryon asymmetry, while the contribution from $N_3$ partially
compensates it. Their combined contribution gives
$
Y_B=8.7027\times10^{-11},
$
which is in excellent agreement with the observed value
$Y_B^{\mathrm{obs}}\simeq8.7\times10^{-11}$.
We have also examined the dependence of the baryon asymmetry on
the flavon-to-cutoff scale ratio $v_\chi/\Lambda$ and the phases
of the higher-dimensional couplings. The numerical results
demonstrate that the magnitude and sign of the generated asymmetry
are sensitive to these parameters, highlighting the important
role of the complex couplings in determining the final baryon
asymmetry.

In conclusion, the present framework demonstrates that the
inclusion of symmetry-allowed higher-dimensional neutrino
interactions can provide the additional CP-violating structure
required for leptogenesis within the original
$A_4\times Z_2\times Z_4$ flavour model. The successful
reproduction of the observed baryon asymmetry, within the adopted
$\eta_1$-channel-dominance and efficiency-factor approximations,
establishes a connection between the flavour structure responsible
for neutrino masses and mixing and the high-energy dynamics
responsible for generating the baryon asymmetry of the Universe.
An important feature of this extension is that it achieves this
without introducing any additional flavon fields or altering the
underlying discrete flavour symmetry.


\appendix

\section*{Appendix A}
\subsection*{Basic properties of the $A_4$ group}

\setcounter{equation}{0}
\renewcommand{\theequation}{A\arabic{equation}}

The group $A_4$, known as the alternating group of degree four, 
is formed by the twelve even permutations of four elements. 
Geometrically, it corresponds to the group of proper rotations 
that leave a regular tetrahedron invariant. The group possesses 
four inequivalent irreducible representations, comprising three 
one-dimensional representations, denoted by $\mathbf{1}$, 
$\mathbf{1}'$, and $\mathbf{1}''$, and one three-dimensional 
representation, denoted by $\mathbf{3}$.

The direct product of two triplet representations can be 
decomposed into irreducible components as
\begin{equation}
\mathbf{3}\otimes \mathbf{3}
=
\mathbf{1}\oplus \mathbf{1}'\oplus \mathbf{1}''
\oplus \mathbf{3}_{s}\oplus \mathbf{3}_{a}.
\end{equation}

The multiplication rules involving the non-trivial singlet 
representations are expressed as
\begin{equation}
\mathbf{1}'\otimes \mathbf{1}' = \mathbf{1}'', \qquad
\mathbf{1}'\otimes \mathbf{1}'' = \mathbf{1}, \qquad
\mathbf{1}''\otimes \mathbf{1}'' = \mathbf{1}'.
\end{equation}

To explicitly demonstrate the decomposition of the product 
of two triplets, let
$a=(a_1,a_2,a_3)$ and $b=(b_1,b_2,b_3)$ denote two 
independent triplet representations. Their corresponding 
symmetric and antisymmetric triplet combinations, along with 
the three singlet contractions, are given by
\begin{align}
(\mathbf{3}\otimes \mathbf{3})_{\mathbf{3}_{s}}
&=
(a_{2}b_{3}+a_{3}b_{2},\;
a_{3}b_{1}+a_{1}b_{3},\;
a_{1}b_{2}+a_{2}b_{1}), \\
(\mathbf{3}\otimes \mathbf{3})_{\mathbf{3}_{a}}
&=
(a_{2}b_{3}-a_{3}b_{2},\;
a_{3}b_{1}-a_{1}b_{3},\;
a_{1}b_{2}-a_{2}b_{1}), \\
(\mathbf{3}\otimes \mathbf{3})_{\mathbf{1}}
&=
a_{1}b_{1}+a_{2}b_{2}+a_{3}b_{3}, \\
(\mathbf{3}\otimes \mathbf{3})_{\mathbf{1}'}
&=
a_{1}b_{1}+\omega a_{2}b_{2}
+\omega^{2}a_{3}b_{3}, \\
(\mathbf{3}\otimes \mathbf{3})_{\mathbf{1}''}
&=
a_{1}b_{1}+\omega^{2}a_{2}b_{2}
+\omega a_{3}b_{3},
\end{align}
where $\omega=e^{2\pi i/3}$ denotes the cube root of unity, 
satisfying $\omega^3=1$ and $1+\omega+\omega^2=0$.

\end{document}